\documentclass[11pt]{article}
\usepackage[T1]{fontenc}
\usepackage{lmodern}
\usepackage[margin=1in]{geometry}
\usepackage{amsmath,amssymb,amsthm}
\usepackage[hidelinks,pdfusetitle]{hyperref}

\newtheorem{theorem}{Theorem}
\newtheorem{lemma}[theorem]{Lemma}
\newtheorem{corollary}[theorem]{Corollary}
\theoremstyle{definition}
\newtheorem{definition}[theorem]{Definition}

\title{Explicit Strongly Polynomial Bounds for\texorpdfstring{\\}{ }%
 Mean-Payoff and Parity Games}
\author{Carlo Comin}
\date{}

\begin{document}
\maketitle

\begin{abstract}
We give explicit strongly polynomial bounds for finite deterministic
turn-based games on $n$ vertices and $m$ directed edges. For integer-reward
mean-payoff games, $O(m+n^{175})$ arithmetic operations suffice to compute
all values and optimal positional strategies for both players. For parity
games with $d$ distinct priorities, $O(m+n^{159}(d+1)^4)$ operations
suffice to compute both winning regions and positional winning
strategies. The worst-case parity bound is $O(m+n^{163})$. Intermediate
numbers have bit length polynomial in the binary input length.
We first approximate the values of a discounted game, in which
successive rewards receive geometrically decreasing weights.
One move of lookahead at the approximate values then gives exact
strategies for the original game. To find the approximation we refine
OpenAI's recursive price search. A market of weighted predictions
selects trial values, and the signs of the one-move corrections guide
the search. We bound the number of trials by testing the same
recursive return at several thresholds. We reduce the work per trial
by maintaining the weights across calls and choosing prices from a
deterministic weighted sample.
We give self-contained proofs of these bounds using standard results
on positional determinacy, lattice reduction, and the ellipsoid method.
We also derive stronger bounds using the search algorithms and
certified parameter inequalities of Hajiaghayi and Mittal. Their price search gives
$O(m+n^{58.70})$ operations for mean-payoff games, and their fixed-point
algorithm gives $O(m+n^{40}(d+1))$ for parity games.
\end{abstract}

\section{Introduction}
\label{sec:introduction}

An arena is a finite directed graph in which each vertex has an outgoing
edge and belongs to one of two players. The owner chooses the next edge.
In a mean-payoff game the players maximize or minimize the long-run
average edge reward, taking the limit inferior when the averages
oscillate. The value is the payoff Max can guarantee from below and
Min from above. In a parity game each vertex carries an integer priority.
Even wins if the largest priority seen infinitely often is even. A
player's winning region consists of the starting vertices from which
that player can force a win. A positional strategy is memoryless,
i.e., its choice depends only on the current vertex.

A strongly polynomial algorithm uses a number of arithmetic and
comparison steps polynomial in the numbers of vertices, edges, and
distinct priorities, independently of the input bit lengths. Its
intermediate numbers have bit length polynomial in the binary input
length. OpenAI obtained such a bound for mean-payoff games using
a search shared with its linear programming algorithm
\cite[Theorem~11]{openai2026strongly}. We refine this search.
A collection of weighted predictors, called a market, helps choose
each trial vector. Our first algorithm consults the full market.
The second consults a sample representing its weights.

The search approximates the values of a discounted game. Each
successive reward receives a fraction $\beta\in(0,1)$ of the preceding
weight. Given trial values $x$, the Bellman map $F$ looks one move
ahead at each vertex, using $x$ for the continuation values and
taking the best choice for the owner. The discounted value vector
is a fixed point, a vector $v^*$ satisfying $F(v^*)=v^*$.
Section~\ref{sec:discount} shows why a sufficiently accurate
approximation gives exact optimal choices in the original game.

\begin{theorem}[Exact-market bounds]
\label{thm:exact-market}
Let $G$ be a finite deterministic turn-based arena without sinks, with
$n$ vertices and $m$ edges.
\begin{enumerate}
  \item For integer-reward mean-payoff games on $G$, a deterministic
  algorithm computes all exact values and optimal positional strategies
  for both players in $O(m+n^{181})$ arithmetic operations.
  \item For parity games on $G$ with $d$ distinct priorities, a
  deterministic algorithm computes both winning regions and positional
  winning strategies in $O(m+n^{161}(d+1)^5)$ arithmetic operations.
  In particular, the worst-case bound is $O(m+n^{166})$. The
  algorithm assumes constant-time access to the least significant
  bit of each priority, the bit that gives its parity.
\end{enumerate}
The bounds count exact rational arithmetic, comparisons, and operations
on indices of the stored data.
Every intermediate number has bit length polynomial in the binary
input length.
\end{theorem}

\begin{theorem}[Sampled-market bounds]
\label{thm:sampled-market}
Under the hypotheses of Theorem~\ref{thm:exact-market}, the same outputs
can be computed deterministically in $O(m+n^{175})$ arithmetic operations
for integer-reward mean-payoff games and $O(m+n^{159}(d+1)^4)$ for parity
games with $d$ distinct priorities. The latter is $O(m+n^{163})$ in the
worst case. The bit-length guarantee of Theorem~\ref{thm:exact-market}
continues to hold.
\end{theorem}

The proofs of Theorems~\ref{thm:exact-market} and~\ref{thm:sampled-market}
are self-contained up to classical results on positional determinacy,
LLL lattice reduction, and the ellipsoid method. We state the
properties of these tools where the proofs use them.

Hajiaghayi and Mittal record strong polynomiality for deterministic
mean-payoff games and polynomial time for parity games
\cite[Section~13.2, Table~2]{hajiaghayiMittal2026}.
To obtain the explicit degrees below, Section~\ref{sec:external-search}
verifies the hypotheses of their searches, counts the calls for one
arena, and includes the cost of each graph evaluation.

\begin{corollary}[Game bounds from the Hajiaghayi--Mittal searches]
\label{cor:external-search}
Under the hypotheses and cost model of Theorem~\ref{thm:exact-market},
all values and both optimal positional strategies in an integer-reward
mean-payoff game can be computed deterministically in $O(m+n^{58.70})$
operations. Both winning regions and positional winning strategies in
a parity game can be computed deterministically in $O(m+n^{40}(d+1))$
operations, hence in $O(m+n^{41})$. All intermediate numbers have bit
length polynomial in the binary input length.
\end{corollary}

\subsection*{The game algorithm}

Both game reductions use one discounted fixed point per arena.

For mean payoff we first compress the rewards, preserving the order of
means on simple cycles (cycles with no repeated vertex before returning
to the start)~\cite{frankTardos1987}. For parity we encode priorities
as integer rewards so that a simple cycle has positive mean exactly
when its largest priority is even~\cite[Section~3]{jurdzinski1998}.
In both cases we approximate $v^*$ and choose the best edge in each
Bellman row. The possible loss is smaller than the gap between
distinct cycle means, so the chosen strategies are optimal.

\paragraph{Running example.}
Max owns $a$ and $c$, and Min owns $b$. Take the rewards below
multiplied by any positive integer $M_0$.
\[
\begin{array}{c|rrrrrrr}
 \text{edge} & aa & ab & ba & bb & bc & ca & cc\\ \hline
 w/M_0       &  0 &  2 &  0 &  2 &  2 &  0 &  4
\end{array}
\]
If Max chooses $a\to b$ and $c\to c$, and Min chooses $b\to a$, play
from $a$ or $b$ alternates between them. From $c$ it stays at $c$.
The payoffs are $M_0,M_0,4M_0$. We will recover these choices from the
Bellman equations.

For games a price vector represents a trial value vector $x$.
The residual $F(x)-x$ records the change made by one Bellman update.
With one coordinate, its sign tells us which side of $x$
contains $v^*$, so bisection suffices. With several coordinates we
measure distance by the largest coordinate difference,
$\|x-y\|_\infty=\max_i|x_i-y_i|$. The map is a contraction because
$\|F(x)-F(y)\|_\infty\leq\beta\|x-y\|_\infty$. In particular,
$\|F(x)-v^*\|_\infty<\|x-v^*\|_\infty$ whenever $x\ne v^*$.
Thus if coordinate $i$ has the largest absolute error, $F_i(x)$
lies closer to $v_i^*$ than $x_i$ does, and $F_i(x)-x_i$ points
toward $v_i^*$. Every sign of $F(x)-x$ is available from the graph.
The search must decide where to try next without knowing which
coordinates have the largest error. Section~\ref{sec:sign-reduction}
shows on the running example that a sign at another coordinate can
even point away from the solution.

One \emph{sign-oracle call} returns these signs for all vertices.
An expert bids on four signed coordinates $(i,h)$, where $h=\pm1$.
At price $p$ its surplus on a bid is the bid minus $hp_i$. The expert
uses a threshold as a reference level. A bid's utility is its surplus
minus this threshold, and abstention gives zero. The market seeks prices
where the weighted average of the experts' best utilities is small.
OpenAI's recursion sends part of each expert's weight into a child
call~\cite[Sections~6.1--6.5]{openai2026strongly}. We test the same
returned price against several thresholds, chosen from the parent
surpluses. A success identifies reliable feedback at the parent.
A failure forces a lower bound on the weights the child returns.

In the abstract search, demands are lower bounds on signed prices.
For $N$ coordinates and integer demands of magnitude at most $R$, put
$L=1+\lceil\log_2(NR+2)\rceil$. OpenAI uses $O(N^{60}L)$ sign
queries~\cite[Section~6.6]{openai2026strongly}. Section~\ref{sec:search}
gives $O(N^{p_*}L)$ with $p_*=\ln(23401)/\ln(100/77)<38.5$.
Section~\ref{sec:market} shows how to store experts with identical
updates together. Appendix~\ref{app:sampling} uses these groups to
build a weighted sample once per proposal. Section~\ref{sec:counts}
combines the number of proposals with the cost of computing each one.

\subsection*{Related work}

\paragraph{Why linear programming uses prices.}
A linear program (LP) optimizes a linear function subject to linear
inequalities. Consider the feasibility question $Ax\leq b$. A
solution gives the nonnegative slack vector $b-Ax$. If the system
is infeasible, Farkas' lemma gives a vector $u\geq0$ with
$A^{\mathsf T}u=0$ and $b^{\mathsf T}u<0$. Indeed, weighting the
inequalities by $u$ would give the contradiction $0\leq b^{\mathsf T}u$.
OpenAI searches for either certificate in a pair of orthogonal spaces.
The first consists of vectors $(\lambda b-Ax,\lambda)$, the second of
$(u,-b^{\mathsf T}u)$ with $A^{\mathsf T}u=0$. In each space the
desired certificate is nonnegative with positive last coordinate.
In the first space, division by $\lambda>0$ recovers a feasible point.

A small entry can be hard to detect. For example, scaling the
second coordinate of $(1,2^{-40})$ by $2^{40}$ makes both entries
equal. An LP price specifies reciprocal scale factors for a coordinate
in the two spaces, preserving orthogonality. A query distinguishes
the two sides where a rescaled entry is sufficiently large.
Approximations to logarithms of determinants preserve the comparisons.
When the current scales cannot express a required comparison, the LP
algorithm adds a scale and restarts. The number of restarts is
polynomial in the dimensions. For games, the Bellman map supplies the
signs directly throughout one search~\cite[Sections~2--5 and~8]{openai2026strongly}.

\paragraph{Other game and fixed-point bounds.}
Comin and Rizzi~\cite[Section~4]{cominRizzi2017} compute the values
and an optimal positional strategy for one player in $O(mn^2W)$ time,
where $W$ is the maximum absolute integer reward (taken to be at least
one). This bound is pseudo-polynomial because it depends on $W$ itself,
which can be exponential in its binary length. The bound is smaller
for modest $W$. Section~\ref{sec:weight-comparison} compares it with
the sampled-market and the attributed bounds.

Fearnley~\cite[Theorem~3.9 and Section~4]{fearnley2026contraction}
uses OpenAI's recursive search to approximate the fixed point of a
general $\ell_\infty$ contraction. Either his solver or ours can
perform the fixed-point step for the same mean-payoff or parity game.
Both use the discounted Bellman map $F$, with one coordinate per
vertex. Fearnley's formulation uses the cube $[0,1]^n$, obtained
from our cube $[-1,1]^n$ by the affine change $x\mapsto(x+\mathbf{1})/2$.
This change preserves the contraction factor and rescales tolerances
by a factor of two. In our coordinates, if $F$ has contraction factor
$\beta$ and fixed point $v^*$,
a residual $\|F(x)-x\|_\infty\leq(1-\beta)e$ guarantees
$\|x-v^*\|_\infty\leq e$. Lemma~\ref{lem:discount-recovery} then
recovers exact strategies from either approximation.

On a grid of dimension $N$ and width $q$, Fearnley finds a hidden
vector in $O(N^{60}\log_2(Nq))$ sign queries. At the residual
tolerance above, his grid spacing is of order $(1-\beta)^2e$.
Hence $N=n$ and $\log_2(nq)=O(L)$ for the precision parameter $L$
in Section~\ref{sec:sign-reduction}. On this game his analysis gives
$O(n^{60}L)$ Bellman evaluations, with a dimension exponent of about
$59.02$ before rounding. Our pivot analysis gives $O(n^{p_*}L)$ evaluations for the same
task. It uses only the sign guarantees of Section~\ref{sec:search}.
The game determines $L$ and the cost of evaluating the signs.

For work outside the sign oracle, Fearnley proves a bound of
$O((N+\log_2 q)^{1295})$ bit operations. Our game theorems count
arithmetic operations, including the cost of every Bellman evaluation.
This measures how the work grows with the arena size independently of
the bit lengths of the rewards or priorities. Even a single vertex with
a self-loop of positive integer reward $W$ has exact value $W$, whose
binary output takes $\lfloor\log_2 W\rfloor+1$ bits. We bound all
intermediate bit lengths by a polynomial in the binary input length.
A comparison of total bit complexity would require explicit bit costs
for our arithmetic and for the oracle in Fearnley's solver.

Lu, Xiao, and Fang~\cite[Theorems~1 and~2]{luXiaoFang2026stochastic}
solve stochastic mean-payoff games with real data in
$(n+m+2)^{O(2^k)}$ operations. Here $k$ counts the vertices where
a probability distribution selects the successor. Their deterministic
discounted solver repeatedly improves a current strategy, using price
search in each round for a fixed-point computation with bounded
coordinates.
For $k=0$ their bound is polynomial with an unspecified degree.
We give explicit exponents for integer-reward games by recovering
both optimal strategies from a single discounted fixed-point
approximation.

\section{Preliminaries}
\label{sec:preliminaries}

\subsection*{Notation and cost model}

For vectors $x,y\in\mathbb R^I$ indexed by a finite nonempty set $I$, write
\[
  \begin{aligned}
    \|x\|_1 &= \sum_{i\in I}|x_i|, &
    \|x\|_2 &= \left(\sum_{i\in I}x_i^2\right)^{1/2},\\
    \|x\|_\infty &= \max_{i\in I}|x_i|, &
    \langle x,y\rangle &= \sum_{i\in I}x_i y_i.
  \end{aligned}
\]
These norms serve different purposes. For a vector of values indexed
by vertices, $\|x-y\|_\infty$ is the largest error at any starting
vertex. For a vector of integer coefficients indexed by edges,
$\|a\|_1$ counts the total absolute multiplicity with which edges
enter a comparison. We write $\langle w,a\rangle=\sum_e w(e)a_e$
for the corresponding linear combination of rewards.
The sign function is $-1$, $0$, or $1$ according as its argument is
negative, zero, or positive. We write $\ln$
for the natural logarithm and $\log_2$ for the binary logarithm.
The notation $\widetilde O$ suppresses factors polylogarithmic in the
size parameters, that is, factors bounded by fixed powers of
logarithms of those parameters. A dyadic rational is a number
$k/2^j$ with integers $k$ and $j\geq0$. The floor $\lfloor x\rfloor$
and ceiling $\lceil x\rceil$ are the nearest integers weakly below
and weakly above $x$, respectively.

We count exact rational arithmetic operations, comparisons, and
ordinary operations on indices of the stored data. The graph is
given by adjacency lists. In a parity game the binary input record
for each priority provides constant-time access to its least
significant bit. Bit lengths refer to the binary lengths
of integers and of numerators and denominators of rationals.
The operation count and the bounds on intermediate bit lengths
are established separately.

\begin{definition}[Arena and play]
A deterministic turn-based arena is a finite directed graph $G=(V,E)$,
with $E\subseteq V\times V$, and a partition
$V=V_{\mathrm{Max}}\sqcup V_{\mathrm{Min}}$. We allow self-loops.
We assume that $V$ is nonempty and every vertex has an outgoing edge.
A play from $v_0$ is an infinite sequence $v_0e_0v_1e_1\cdots$ in which
$e_t$ is an edge from $v_t$ to $v_{t+1}$ chosen by the owner of $v_t$.
\end{definition}

\begin{definition}[Strategies]
A strategy for player $P$ assigns an outgoing edge to each finite play
prefix ending at a vertex owned by $P$. The strategy is positional if
the assigned edge depends only on the last vertex. A pair $(\sigma,\tau)$
of strategies for Max and Min, respectively, determines a unique play
$\pi(v;\sigma,\tau)$ from each starting vertex $v$.
\end{definition}

\begin{definition}[Mean-payoff games]
A mean-payoff game is an arena equipped with an integer reward function
$w\colon E\to\mathbb Z$. The payoff of a play $\pi=v_0e_0v_1e_1\cdots$ is
\[
  \operatorname{MP}_w(\pi)
  = \liminf_{T\to\infty}\frac{1}{T}\sum_{t=0}^{T-1} w(e_t).
\]
Here the limit inferior of averages $a_T$ is
$\lim_{k\to\infty}\inf_{T\geq k}a_T$. It agrees with the ordinary
limit when the averages converge and also assigns a payoff when they
oscillate. Max seeks to maximize this payoff and Min seeks to minimize it.
\end{definition}

\begin{definition}[Value and optimal strategies]
For a starting vertex $v$, the lower and upper values are, respectively,
\[
  \sup_\sigma \inf_\tau \operatorname{MP}_w(\pi(v;\sigma,\tau))
  \qquad\text{and}\qquad
  \inf_\tau \sup_\sigma \operatorname{MP}_w(\pi(v;\sigma,\tau)),
\]
where $\sigma$ and $\tau$ range over the strategies of Max and Min,
respectively. When the two quantities coincide, their common value is
denoted by $\operatorname{val}_w(v)$. A strategy is optimal if, from
every starting vertex $v$ and against every opposing strategy, it
guarantees a payoff of at least $\operatorname{val}_w(v)$ for Max or at most
$\operatorname{val}_w(v)$ for Min.
\end{definition}

\begin{theorem}[Positional determinacy]
\label{thm:mean-payoff-determinacy}
Every mean-payoff game has a value at each vertex. Each player has a
single positional strategy that is optimal from every starting
vertex~\cite{ehrenfeuchtMycielski1979,bjorklundSandbergVorobyov2004}.
\end{theorem}

\begin{definition}[Parity games]
A parity game is an arena equipped with a priority function
$\kappa\colon V\to\mathbb Z$. Even controls $V_{\mathrm{Max}}$ and Odd
controls $V_{\mathrm{Min}}$. The parity of the largest priority that
occurs infinitely often determines the winner. A strategy is winning
from $v$ if it guarantees a win from $v$ against every opposing
strategy. A player's winning region consists of the vertices from
which that player has a winning strategy.
\end{definition}

\begin{theorem}[Positional determinacy for parity games]
The winning regions of Even and Odd partition $V$. Each player has
a single positional strategy that wins from every vertex in that
player's winning region~\cite[Corollary~6.2]{bjorklundSandbergVorobyov2004}.
\end{theorem}

\section{Game reductions}
\label{sec:reductions}

Both reductions end with the same calculation. We choose bounded
integer rewards, discount them, and find a sufficiently accurate
value vector. The first two subsections explain which rewards to use.
The last two show how accurate the vector must be and what information
the graph supplies to the search.

\subsection{Reward compression}

For a simple directed cycle $C$, let
\[
  \mu_w(C)=\frac{1}{|C|}\sum_{e\in C}w(e)
\]
denote its mean reward. A pair of positional strategies fixes one
outgoing edge at each vertex, so the resulting play from any starting
vertex eventually repeats a simple cycle. Its payoff is the mean
reward of that cycle.

\begin{lemma}[Preserving cycle-mean order]
\label{lem:cycle-mean-order}
Let $w,\widehat w\colon E\to\mathbb Z$ be reward functions on the same
arena. Suppose that for all simple directed cycles $C,C'$,
\[
  \mu_w(C)\leq \mu_w(C')
  \quad\Longleftrightarrow\quad
  \mu_{\widehat w}(C)\leq \mu_{\widehat w}(C').
\]
Then each player has the same set of optimal positional strategies
under $w$ and $\widehat w$.
\end{lemma}

\begin{proof}
Applying the hypothesis to both $(C,C')$ and $(C',C)$ shows that
equality and strict order of cycle means are preserved. Thus
$f(\mu_w(C))=\mu_{\widehat w}(C)$ defines a strictly increasing
bijection between the two sets of simple-cycle means.
For any starting vertex and any
pair of positional strategies, $f$ maps the payoff under $w$ to
the payoff under $\widehat w$.

Fixing a positional strategy means deleting all the other outgoing
edges at its player's vertices. Theorem~\ref{thm:mean-payoff-determinacy}
applies to this smaller arena, so the opponent has a positional
best response, one that achieves the opponent's optimal payoff.
Thus the value and the payoff guaranteed
by each positional strategy are obtained by taking minima and maxima
over positional strategies. Since $f$ commutes with these extrema,
a strategy guarantees the value at every vertex under $w$ exactly
when it does so under $\widehat w$.
\end{proof}

Let $\chi_C\in\{0,1\}^{E}$ be the edge-incidence vector of a simple
cycle $C$. The order of $\mu_w(C)$ and $\mu_w(C')$ is determined by
the sign of
\[
  \big\langle w,\,|C'|\chi_C-|C|\chi_{C'}\big\rangle.
\]
The coefficient vector has $\ell_1$-norm at most
$2|C||C'|\leq 2n^2$. Thus it suffices to preserve the sign of
$\langle w,a\rangle$ for every $a\in\mathbb Z^{E}$ with
$\|a\|_1\leq 2n^2$.

\begin{lemma}[Reward compression]
\label{lem:reward-compression}
Let $w\colon E\to\mathbb Z$ be a reward function on an $n$-vertex
arena. In $O(n^{40})$ arithmetic operations, we can compute
$\widehat w\colon E\to\mathbb Z$ with $O(n^4)$ bits per reward such that
\[
  \operatorname{sgn}\langle w,a\rangle
  = \operatorname{sgn}\langle \widehat w,a\rangle
  \qquad
  \text{for all }a\in\mathbb Z^E\text{ with }\|a\|_1\leq 2n^2.
\]
Every intermediate number has bit length polynomial in the binary
input length.
\end{lemma}

The compression lemma applies to all short integer vectors at once.
In particular, its algorithm can preserve the order of all cycle means
without listing the cycles of the arena.
Appendix~\ref{app:compression} proves the required case of the
compression theorem of Hajiaghayi and Mittal~\cite[Theorem~8.2]{hajiaghayiMittal2026}
and bounds the arithmetic cost of constructing the rewards.

By Lemmas~\ref{lem:cycle-mean-order} and~\ref{lem:reward-compression},
optimal positional strategies for $\widehat w$ are also optimal for $w$.
Fix a pair of such strategies and let $C_v$ be the cycle reached from
$v$. Then $\operatorname{val}_w(v)=\mu_w(C_v)$. We compute all values
in $O(n)$ arithmetic operations by traversing the successor graph,
computing each cycle mean with the original rewards, and assigning
that mean to every vertex that reaches the cycle.

In the running example, dividing the rewards by $M_0$ preserves
cycle-mean order, including ties. It gives a valid compression
to the rewards in the displayed table even if $M_0$ has a long
binary encoding. We use this compressed vector in the example.

\subsection{Reduction of parity games}
\label{sec:parity-reduction}

We use a signed-power encoding of priorities~\cite[Theorem~4]{jurdzinski1998}.
Let $r(u)\in\{0,\ldots,d-1\}$ be the rank of $\kappa(u)$ among the
distinct priorities in increasing order. Set $B=2n+1$ and assign each
edge $(u,v)$ the reward
\[
  w(u,v)=(-1)^{\kappa(u)}B^{r(u)}.
\]
The rank determines the magnitude and the original priority determines
the sign. For example, priorities $2$ and $4$ have different ranks
and both give positive rewards.
On a simple cycle whose largest rank is $j$, the terms of rank $j$
have the same sign and magnitude $B^j$. The terms of smaller rank
have total absolute value at most $nB^{j-1}<B^j$. Thus the cycle mean
is positive if its largest priority is even and negative if it is odd.

At each vertex $v$, an optimal positional pair induces a cycle whose
mean is $\operatorname{val}_w(v)$, so this value is nonzero. If
$\operatorname{val}_w(v)>0$, Max's optimal strategy yields a positive
cycle mean against every positional response. If Odd could win
against that strategy, positional determinacy in the arena with
Max's choices fixed would give Odd a positional winning response.
Thus Max's strategy wins for Even from every vertex of positive
value. The symmetric argument gives a winning strategy for Odd
from every vertex of negative value. The two sign classes are
therefore the winning regions.

We obtain the ranks by sorting the $n$ priorities. We determine their
parities with one least-significant-bit read per vertex. Computing the first $d$
powers of $B$ by successive multiplication and assigning the rewards
to the edges takes $O(m+d)$ further operations. The encoding therefore
uses $O(m+n\log_2(n+1))$ operations and $O(d\log_2(n+1))$ bits per
reward. We use these rewards directly in the discounted computation.

On the same arena, assign priorities $0,1,2$ to $a,b,c$.
Every edge leaving $a$, $b$, or $c$ has reward $1$, $-7$, or
$49$, respectively. The cycle $a\to b\to a$ has total reward
$-6$ and largest priority $1$. Even can stay at $a$ or $c$, and
Odd can stay at $b$. The winning regions are therefore
$\{a,c\}$ and $\{b\}$, respectively.

\subsection{Recovering strategies from a discounted fixed point}
\label{sec:discount}

Let $w'$ denote either the compressed rewards or the rewards from the
parity encoding. Set $U=\max(1,\|w'\|_\infty)$ and $r_{ij}=w'(i,j)/U$.
Choose a power of two $t$ with $1/(128n^3U)<t\leq1/(64n^3U)$
and put $\beta=1-t$. The normalized discounted payoff of a play
is $t\sum_{j\geq 0}\beta^j r_j$, where $r_j$ is its reward at step $j$.
Define $F\colon[-1,1]^n\to[-1,1]^n$ by
\[
  F_i(x)=\operatorname{ext}_{(i,j)\in E}
       \{t r_{ij}+\beta x_j\},
\]
where $\operatorname{ext}$ is a maximum at Max vertices and a minimum
at Min vertices. Each edge score consists of the first reward and a
discounted estimate of the value at the next vertex. Changing that
estimate by at most $h$ changes every edge score by at most $\beta h$.
Taking a maximum or a minimum preserves this bound, so $F$ is a
$\beta$-contraction in the sup norm. Consequently $F$ has a unique
fixed point $v^*$. Indeed, starting from zero and iterating $F$, the
distances between successive iterates decrease at least geometrically.
The iterates therefore converge in the closed cube, and continuity
gives a fixed point. Two fixed points at distance $d$ would satisfy
$d\leq\beta d$, forcing $d=0$.
This fixed point is the discounted value vector. To see this,
fix the maximizing edges at $v^*$. At every step against any Min
strategy, the immediate normalized reward plus the discounted next
component of $v^*$ is at least the current component. Summing these
inequalities after multiplication by the appropriate powers of
$\beta$ gives the lower guarantee as the terminal term tends to zero.
The minimizing edges give the upper guarantee by the reverse
inequality. This also proves positional optimality for every arena
obtained by restricting either player's edges.

\paragraph{Running example.}
The compressed rewards have $U=4$. The Bellman rows are
\[
\begin{aligned}
 F_a(x)&=\max\{\beta x_a,\ t/2+\beta x_b\},\\
 F_b(x)&=\min\{\beta x_a,\ t/2+\beta x_b,\ t/2+\beta x_c\},\\
 F_c(x)&=\max\{\beta x_a,\ t+\beta x_c\}.
\end{aligned}
\]
The edges $ab,ba,cc$ give
$v^*=(1/(2(1+\beta)),\,\beta/(2(1+\beta)),\,1)$.
Substituting this vector shows that all three edges strictly
extremize their rows. For example, at $b$ the edge to $a$ gives
$v_b^*$, the loop gives $t/2+\beta v_b^*>v_b^*$, and the edge
to $c$ gives $t/2+\beta$, which is greater still. The recovery
lemma makes these choices optimal for the compressed mean-payoff
game. Evaluating their cycles with the original rewards gives
$(M_0,M_0,4M_0)$.

There are two sources of error when extracting a strategy. Discounting
gives extra weight to the finite path before play reaches a cycle.
Choosing edges at an approximate value vector can introduce a further
loss. The next lemma bounds their combined effect after one player's
chosen edges have been fixed. A positive loss would then have to span
the gap between two distinct cycle means.

\begin{lemma}[Exact recovery at finite precision]
\label{lem:discount-recovery}
Suppose $x\in[-1,1]^n$ and $\|x-v^*\|_\infty\leq e$ for
$0<e\leq t/(16n^2U)$. Choosing an extremizing edge in each row of
$F(x)$ gives optimal positional strategies for the mean-payoff game
with rewards $w'$.
\end{lemma}

\begin{proof}
Under any positional pair, let $p$ be the length of the transient
prefix and $q$ the length of the simple cycle, so $p+q\leq n$.
Let $\mu$ be the normalized cycle mean. In any partial sum of
$r_j-\mu$, complete traversals of the cycle contribute zero. At most
$p+q-1\leq n-1$ terms remain, each of absolute value at most two.
Summation by parts gives
\[
 \left|t\sum_{j\geq0}\beta^j(r_j-\mu)\right|
 =\left|t^2\sum_{k\geq1}\beta^{k-1}
                  \sum_{j=0}^{k-1}(r_j-\mu)\right|
 \leq 2(n-1)t.
\]
Both payoffs admit optimal positional strategies, so taking the
minima and maxima over positional pairs gives the same bound
on the difference of the value vectors. This reasoning also applies
when either player's positional strategy is fixed.

Fix either player's chosen edges and let $F'$ be the restricted
Bellman map. Each retained choice attains its row extremum at $x$,
so $F'(x)=F(x)$ even if several edges tie. Both maps are
$\beta$-contractions. Comparing them first at $x$ and then at $v^*$
gives $\|F'(v^*)-v^*\|_\infty\leq 2\beta e$, since $F(v^*)=v^*$.
Let $v'$ be the fixed point of $F'$. The triangle inequality gives
\[
 \|v'-v^*\|_\infty
 \leq \beta\|v'-v^*\|_\infty+\|F'(v^*)-v^*\|_\infty.
\]
Hence $\|v'-v^*\|_\infty\leq 2\beta e/(1-\beta)\leq 2e/t$.
The discounted and mean-payoff values differ by at most $2(n-1)t$
in each coordinate, both in the original arena and in the restricted
arena. Fixing the strategy changes the discounted value by at most
$2e/t$. The mean-payoff loss is thus at most
$4(n-1)t+2e/t\leq 1/(4n^2U)$.
Both mean-payoff values are normalized simple-cycle means by
positional determinacy. For cycles of lengths $q,q'\leq n$ and
integer reward sums $a,a'$, their difference is
$(aq'-a'q)/(Uqq')$. A nonzero difference has magnitude at least
$1/(Un^2)$, greater than the loss bound. The chosen strategy therefore
achieves the value at every vertex, for either choice of player.
\end{proof}

\subsection{A sign oracle for the fixed point}
\label{sec:sign-reduction}

Choose a power of two $e$ with $t/(32n^2U)<e\leq t/(16n^2U)$. Write $N=n$, set $\Delta=te/16$, and take
$R=\lceil 2/\Delta\rceil$. For a price vector $p\in\mathbb R^N$ put
$z=\Delta p$. Extend $F$ to all of $\mathbb R^N$ by replacing each
input coordinate below $-1$ by $-1$ and each above $1$ by $1$.
This clipping cannot increase distances. Return the signs of $F_i(z)-z_i$, resolving
zero by a fixed sign. This evaluation costs $O(m+n)$ operations.

The oracle sees $F(z)-z$, while the accuracy requirement concerns
$v^*-z$. To connect them, regard each coordinate as having two possible
requests. Raise the price if the estimate is too low and lower it if
the estimate is too high. We describe these requests using $v^*$ only
to prove that the signs returned by the oracle are sufficient.

Call each signed coordinate $(i,h)$ a \emph{slot}. Its sign is
$h\in\{-1,1\}$ and its signed price is $hp_i$. A hypothesis specifies
integer demands for a set of slots. To meet a slot's demand, the price
must satisfy $hp_i\geq a_{i,h}$. For the present oracle, consider the
hypothesis with a demand on every slot given by
\[
 a_{i,h}=\left\lfloor\frac{h v_i^*-e/2}{\Delta}\right\rfloor.
\]
These demands lie in $[-R,R]$. The surplus of slot $(i,h)$ is
$a_{i,h}-hp_i$, and the floor gives
\[
 h(v_i^*-z_i)-e/2-\Delta
 <\Delta(a_{i,h}-hp_i)
 \leq h(v_i^*-z_i)-e/2 .
\]
If $(i,h)$ maximizes the surplus and its surplus is nonnegative,
then $u=h(v_i^*-z_i)\geq e/2$. Comparing this slot's upper bound
with the lower bound for a slot attaining $\|v^*-z\|_\infty$
gives $\|v^*-z\|_\infty\leq u+\Delta$. Thus the maximizing slot's signed
error is within one grid step of the largest error. The extended map
is still a $\beta$-contraction, and $tu\geq te/2=8\Delta$, giving
\[
 h(F_i(z)-z_i)\ \geq\ u-\beta(u+\Delta)\ \geq\ 7\Delta>0.
\]
Thus every maximizing slot of nonnegative surplus receives its
prescribed sign. This is the consistency condition used by the search
in Section~\ref{sec:search}. Its guarantee applies to every consistent
hypothesis, so it meets the demands defined here. The two signed
slots of each coordinate give
$\|\Delta p-v^*\|_\infty\leq e/2+\Delta<e$. Clipping the output
to the cube preserves this bound.

In the running example, take $z=(1/4+t/2,\,1/4,\,1)$.
Both $z_a$ and $z_b$ exceed their fixed-point values. The
error at $b$ is $t/(4(1+\beta))$, and the error at $a$ is
$t/2$ minus that amount, so $a$ has the larger error. The
Bellman map selects $ab,ba,cc$, giving
\[
 F_a(z)-z_a=-t/4,\qquad
 F_b(z)-z_b=(t/2)(\beta-1/2)>0,\qquad
 F_c(z)-z_c=0 .
\]
The sign at $a$ correctly calls for a decrease. The sign
at $b$ calls for an increase, even though $z_b>v_b^*$.

The price search uses the parameter
$L=1+\lceil\log_2(NR+2)\rceil=O(\log_2(n+1)+\log_2(2U))$.
The dyadic $t,e$ and the integer $R$ can be obtained by doubling
and comparisons in $O(L)$ operations. Reward compression gives
$L=O(n^4)$, and the parity encoding gives
$L=O((d+1)\log_2(n+1))$. All oracle outputs can be computed exactly
on the rational prices used below.

\section{Recursive price search}
\label{sec:search}

We use the extremal-price model and recursive market of
OpenAI~\cite[Section~6]{openai2026strongly}. This section specifies
the algorithm and gives the pivot-averaging analysis. A
\emph{slot} is a pair $s=(i,h)$ with $1\leq i\leq N$ and
$h\in\{-1,1\}$. Write $p_s=hp_i$. A hypothesis specifies a set
$S$ of slots and integer demands $a_s\in[-R,R]$ for $s\in S$.
Its surplus at slot $s$ is $a_s-p_s$. A query at $p$ returns an
$N$-vector of signs. A hypothesis is consistent with the query
if, whenever the largest surplus in $S$ is nonnegative, the
answer at coordinate $i$ is $h$ for every maximizing slot $(i,h)$.
A slot meets its demand when its surplus is nonpositive. The
goal is to meet every demand of each hypothesis consistent with
the entire run. Thus a surplus of zero meets the demand and, if
it is maximal, requires the query to return the prescribed sign.
The empty hypothesis imposes no conditions.

For example, a demand $a$ on $(i,+1)$ requires $p_i\geq a$,
and a demand $b$ on $(i,-1)$ requires $p_i\leq-b$. The fixed point
in Section~\ref{sec:sign-reduction} defines one such pair of bounds
for every coordinate. The search knows neither endpoint. It sees only
the signs at the prices it queries.

\subsection{The market and the recursion}

A recursive call is a node of a tree. The initial call is the root,
at depth zero. A call made by a node is its child, one level deeper.
The history at a node lists the proposals made by its ancestors on
the path to that node. An \emph{expert} specifies an ordered list of
four slots $s_1,\ldots,s_4$ with integer bids $b_1,\ldots,b_4$ in
$[-R,R]$. Repetition is allowed. It either
has threshold zero or specifies an additional pivot slot, its bid
in $[-R,R]$, and a depth $j$. The second type bids only at depths
greater than $j$. For pivot slot $s$ with bid $b$ and historical
price $p$ at depth $j$, the threshold is $b-p_s$. Thus a bid
has positive utility only when its surplus exceeds this earlier
pivot surplus. If an expert bids with
threshold $\tau$, its utilities at a price $y$ are
\[
 b_i-\tau-y_{s_i}\quad(1\leq i\leq4),\qquad 0.
\]
The last option is the outside option. An inactive expert has only
that option. Write $U_e(y)$ for the maximum utility of expert $e$.
An expert with positive weight $w_e$ contributes proportionally
to the market objective
\[
 \Phi(y)=\frac{\sum_e w_e U_e(y)}{\sum_e w_e}.
\]
For feedback $v\in\{-1,1\}^N$, a bid at slot $(i,h)$ has gain
$hv_i$ and the outside option has gain zero. The gain $g_e$ used
in the update is the least gain among the expert's maximizing
options.

For example, an expert whose unique best option is $(i,-1)$ gains
one if feedback calls for a decrease at $i$ and loses one if it
calls for an increase. The market chooses a price near the minimum
of $\Phi$. A step in any feedback direction can then reduce $\Phi$
only slightly. Equation~\eqref{eq:finite-step} turns this observation
into a bound on the aggregate gain.

The root starts with weight one on every expert. An internal node
performs its probes sequentially. In one probe it uses the current
weights to choose a proposal $y$ whose coordinates are half-integral,
that is, integer multiples of $1/2$.
Set the child share $\chi=2^{-15}$ and the gain rate $\eta=13/200$.
\begin{enumerate}
 \item Suspend $(1-\chi)w_e$ for each expert and call the child
 with weights $\chi w_e$ and $y$ appended to the price history.
 \item If the child returns price $x$ and weights $w'_e$, query
 the sign vector $z$ at $x$. Set the feedback at coordinate $i$
 to $\operatorname{sgn}(x_i-y_i)$ when $x_i\ne y_i$ and to $z_i$
 when $x_i=y_i$.
 \item Compute $g_e$ at $y$ using this feedback and update the
 weight of expert $e$ to
\begin{equation}
 (1-\chi)w_e(1+\eta g_e)+w'_e .
 \label{eq:recombine}
\end{equation}
\end{enumerate}
To take the coordinatewise median, sort the values in each coordinate
separately and take the middle entry. The node returns this median
of its child prices and its final weights. A leaf, a node with no
children, returns the coordinatewise median
of its history and its incoming weights. All medians have odd
length, so their values are half-integral.

Why can this recursion find a vector meeting unknown demands? Fix
one consistent hypothesis after the search has run. The proof tracks
a distribution on its slots along each path. A slot on which a leaf's
median fails would have gained more mass than the entire distribution.
At an internal node the proof tracks experts whose bids agree with the
hypothesis. A failing median forces a large weighted return from these
experts. At the root this would exceed the growth permitted by the
choice of prices. Depth controls the first argument and the number
of probes per node controls the second.
The proof multiplies a fraction $\delta=9/50$ of the slot mass by $B=4$
before renormalizing. Put $Z=1+(B-1)\delta$, $\theta=B/Z$,
$\alpha=\sqrt B/Z=100/77$, and $K=1+\eta$. The proof sets aside mass for experts that may become active later.
Its initial reserve coefficient is $s_0=31/40$ and its decay factor
per future level is $1/J$, with $J=11/4$. The proof will distinguish
two types of probe. At a failed node a strict majority of its probes
must each contribute at least $\epsilon=4115/10^6$ before the cost
of splitting weights. The resulting target for the node is
$\sigma=996/10^6$ per probe.
Define
\[
 A=1+\frac{s_0J}{J-1},\qquad
 C=\max\left\{\theta^4,\frac{\theta^4}{s_0\delta},J\theta^5\right\}.
\]
Here $A$ bounds the total mass assigned by the proof and $C$ bounds
how much of a parent's mass is needed to account for a child's.
The leaf depth $D$ is the least positive odd integer with
$\alpha^D>2N$. Each nonroot internal node has $r=23401$ probes.
The possible pivot depths are $0,\ldots,D-1$. There are
$E_*=(2N)^4(2R+1)^4(1+2ND(2R+1))$ experts. For either
implementation, use the smallest odd root branching $r_0$ at least
\[
 r+\lceil 2A/\sigma\rceil\lceil\log_2(4E_*+4)\rceil .
\]
Thus $r_0=O(L)$. The number of proposals
$P=r_0(1+r+\cdots+r^{D-1})$ satisfies
\begin{equation}
 P=O(N^{p_*}L),\qquad p_*=\frac{\ln r}{\ln\alpha}<38.5.
 \label{eq:probe-bound}
\end{equation}
Indeed $D\leq\log_\alpha(2N)+2$, and the rational inequality
$(100/77)^{77}>23401^2$ gives the strict comparison.
Depth and branching can be calculated by exact comparisons and
integer powering.

\subsection{The threshold analysis}
\label{sec:pivot-proof}

Fix a complete run and a consistent nonempty hypothesis. All
weights and prices in the run are now fixed. Thresholds,
distributions, and pivots in the following argument are assigned
for the analysis. The algorithm itself never sees them.

A threshold comes with a \emph{descriptor} recording its origin,
either the initial value zero or the pivot slot, its true demand,
and the depth at which its surplus was measured. At the root use
threshold zero and the uniform distribution on $S$. At a node with threshold $t_0$ and distribution $m_0$, lay out
the slots as consecutive intervals of lengths $m_0(s)$ in
$[0,1)$, ordered by decreasing surplus at the current proposal.
Fix a rule for breaking surplus ties. Multiply the first
$\delta$ of the mass by $B$, allowing an interval to be split,
and normalize by $Z$. This defines the child distribution $m_1$,
with $m_1(s)\leq\theta m_0(s)$. A probe is \emph{light} if the
mass of slots with surplus strictly above $t_0$ is at most
$\delta$. Its child keeps the threshold and its descriptor.
Otherwise the probe is \emph{heavy}. Choose any rank
$z\in[0,\delta)$ and take the slot whose interval contains it
as the pivot. Its surplus is the child threshold $t_1>t_0$.
The child records this pivot in its descriptor.
The distribution $m_1$ is independent of the selected pivot.

A \emph{legal assignment} at a node consists of its threshold,
descriptor, and slot distribution obtained by applying these rules
along the path from the root, with any permitted choice of rank
at each heavy probe. The root descriptor is zero.

A price succeeds at a threshold when every surplus is at most
that threshold. If a median violates this one-sided bound on some
signed coordinate, a strict majority of its entries violate the
same bound on that coordinate. Every slot strictly above the child
threshold at the parent proposal receives the full boost. In a light
probe all such slots fit in the first $\delta$ of the mass. In a
heavy probe they all precede the selected pivot rank. If a
leaf's returned median failed, one signed slot would exceed its
final threshold in more than half of the proposals in its
history. Thresholds are nondecreasing along a legal path, and
medians commute with negation. That slot would receive the full
boost in those probes and at least a factor $1/Z$ in all others.
Its mass at the leaf would exceed
$B^{D/2}/(2NZ^D)=\alpha^D/(2N)>1$. Thus every leaf succeeds at
every legally reachable assignment.

\paragraph{Running example.}
The fixed-point hypothesis has six slots, each of root mass $1/6$.
Let $A_i=a_{i,+1}$ be its demand for the positive slot of vertex
$i$. To illustrate a single probe, suppose its proposal $y$ and
its internal child's return $x$ have the following surpluses.
\[
\begin{array}{c|ccc}
 & (a,+1)&(b,+1)&(c,+1)\\ \hline
 A_i-y_i & 4&2&0\\
 A_i-x_i & 3&3&0
\end{array}
\]
The negative slots have negative surplus at both prices, since
$a_{i,-1}+A_i\leq -e/\Delta$. The probe is heavy since $2/6>\delta$.
At ranks in $[0,1/6)$ the pivot is $(a,+1)$ and the child meets
threshold $4$. At ranks in $[1/6,9/50)$ the pivot is $(b,+1)$
and the same child fails at threshold $2$. Its movement gives
feedback $+1$ at $a$ and $-1$ at $b$. A zero-threshold expert
sampling the positive slot of $a$ at least once with its true bid,
and using true bids elsewhere, has gain $+1$. If its weight started
at one, it ends the probe with $(1-\chi)(1+\eta)+w'_e$.

If the parent surplus at $b$ were zero, the proposal would be
light. Its child would keep threshold zero, and this same $x$
would fail. For the leaf calculation, $D=7$ in this arena.
A slot with positive surplus above the assigned final threshold
at the leaf median would have been fully boosted at least four
times. Its mass would be at least $4^4/(6Z^7)>1$.

At depth $l$ the proof assigns each expert a coefficient $\pi_e\geq0$.
These coefficients form a finite measure. They let us take weighted
sums over experts whose bids agree with the fixed hypothesis.
The algorithm has its own weights $w_e$, updated by~\eqref{eq:recombine}.
To assign the first unit of mass in $\pi$, draw four slots independently
from $m_0$, use their true demands as bids, and give the resulting
expert the current threshold descriptor. A tuple $(s_1,\ldots,s_4)$
therefore receives mass $\prod_{i=1}^4 m_0(s_i)$. A later heavy
probe may change the descriptor. To account for experts with those
future descriptors, set aside the following reserves. For each
$j=l,\ldots,D-1$ add a reserve of mass $s_0J^{l-j}$, independently
sampling four slots and one pivot from $m_0$ with true demands
and pivot depth $j$. These experts are inactive at depth $l$.
The total mass is at most $A$.

For each expert let $u_e$ be the ratio of returned to incoming
weight at a node. Define its \emph{bonus} $H_e=\ln(1+\chi u_e/K)$.
Logarithms turn the successive weight multipliers into a sum over
probes. The added one makes the bonus nonnegative even for an expert
that loses weight. Write $H'$ for
the child bonuses at a probe and $\langle\pi,H\rangle=\sum_e\pi_eH_e$.

In the example, the same child return succeeds at $4$ and fails at
$2$. The first fact certifies feedback on the highest-surplus slot.
The second lets us apply an induction hypothesis to the child's
weights. The pivot selects which fact to use after the return is
fixed. Averaging over pivot ranks combines the two bounds.

\begin{lemma}[Weight return at a failed node]
\label{lem:failure-bonus}
Fix a consistent hypothesis in a run with half-integral proposals.
For any legal assignment at an internal node with $T$ probes, failure
of the returned price at the assigned threshold implies
\begin{equation}
 \langle\pi,H\rangle\geq \sigma T.
 \label{eq:failure-bonus}
\end{equation}
\end{lemma}

\begin{proof}
Induct from the leaves, which succeed at every legal assignment.
Fix the assignment at the current node. The same parent measure
$\pi$ applies to all of its probes, and its reserve experts have
zero local gain.

\paragraph{Light probes.}
If a child succeeds at threshold $t_1$, every slot whose parent
surplus is at least $t_1$ receives correct feedback. Its signed
price must weakly increase. A strict increase supplies the correct
sign directly. At equality the slot attains maximum child surplus
$t_1\geq0$, so consistency supplies the sign. Thus when a light
child succeeds, every maximizing bid of a current expert receives
a nonnegative gain, including a possible tie with the outside
option. The weighted log gain at the parent is nonnegative.
If the child fails, it is internal. Its current measure is
bounded expert by expert by $\theta^4$ times the parent current
measure, since each of four slot probabilities grows by at most
$\theta$. A reserve also draws a pivot, and its prefactor grows by
$J$ on descent, giving $J\theta^5$ for the matching reserves.
Since both factors are at most $C$ and $H'\geq0$,
equation~\eqref{eq:failure-bonus} for the child gives
$\langle\pi,H'\rangle\geq \sigma r/C$.

\paragraph{Heavy probes.}
Let $M_x=\max_{s\in S}(a_s-x_s)$ be the largest surplus at the
child's returned price. At rank $z$ the return succeeds if
$M_x\leq t_1(z)$. Since $t_1(z)$ is nonincreasing in $z$, the
successful ranks form an initial interval of length $\lambda$.
For the current component of $\pi$, realize each of the four slot
draws by taking an independent uniform rank in $[0,1)$ and using
the slot containing it. The probability that at least one of these
ranks lies in the successful interval is exactly $1-(1-\lambda)^4$,
even when the interval ends inside a slot. If a draw hits a successful
rank, the corresponding bid has surplus $t_1>t_0$. All maximizing
bids therefore have surplus at least $t_1$ and receive correct
feedback by the preceding argument. Their utility is positive,
so the expert gains $+1$. In all other cases its gain is at least
$-1$. In the running example $\lambda=1/6$, and the
remaining $1/75$ of ranks charges the reserve for the pivot
$(b,+1)$ at depth zero. In general,
the log gain under $\pi$ is at least
\[
 f(\lambda)=(1-(1-\lambda)^4)\ln(1+\eta)
                    +(1-\lambda)^4\ln(1-\eta).
\]
For a failed rank $z$, let $\pi'(z)$ be the child measure at its
chosen threshold. Coordinatewise,
\[
 \int_{\text{failed ranks}}\pi'(z)\,dz\ \leq\ \delta C\,\pi .
\]
For the child current component, fix a tuple and a pivot slot.
The tuple probability grows by at most $\theta^4$, and the length
of ranks selecting the pivot is at most its mass under $m_0$.
The matching parent reserve at depth $l$ has mass $s_0$, giving
the factor $\theta^4/s_0$. For a reserve with depth $j>l$, the
descriptor is independent of the selected pivot. Its pointwise
factor is at most $J\theta^5$, and the integration interval has
length at most $\delta$. These contributions charge disjoint
parent reserves. The integral is a finite sum. Each child measure is weighted by the
length of the interval of failed ranks that selects it.
The failed ranks have total length $\delta-\lambda$. By the
induction hypothesis at each failed rank and $H'\geq0$,
\[
 \langle\pi,H'\rangle
 \geq (1-\lambda/\delta)\,\sigma r/C .
\]
The sum of this bound and $f(\lambda)$ is concave in $\lambda$.
It therefore suffices to check the endpoints. At $\lambda=0$ all
ranks fail, giving $\ln(1-\eta)+\sigma r/C$. At $\lambda=\delta$ all
ranks succeed, giving $f(\delta)$.
Both exceed $\epsilon$, as verified below. The same lower bound
holds for a failed light probe, whose parent log gain is at least
$\ln(1-\eta)$.

\paragraph{Induction.}
For one probe let $u'_e=w'_e/(\chi w_e)$ be the child's return
divided by the weight it received. Dividing~\eqref{eq:recombine}
by the parent's weight $w_e$ gives the multiplier on the left below.
Since $(1-\chi)(1+\eta g_e)\leq K$, we have
\[
 (1-\chi)(1+\eta g_e)+\chi u'_e
 \ \geq\ (1-\chi)(1+\eta g_e)(1+\chi u'_e/K).
\]
The ratio $u_e$ is the product of these multipliers over the $T$
probes. Take logarithms, sum over probes, and use
$H_e\geq \ln u_e-\ln(K/\chi)$. The $\ln(1-\chi)$ term costs at most
$A\chi/(1-\chi)$ per probe after averaging. A majority of
successful light children would make the median meet the node
threshold in every signed coordinate. At failure, more than half
the probes therefore belong to the union of the heavy probes and
the failed light probes. Each of these contributes at least
$\epsilon$ before the splitting cost. Each successful light
probe contributes a nonnegative amount. Thus
\[
 \langle\pi,H\rangle
 \geq T\bigl(\epsilon/2-A\chi/(1-\chi)\bigr)-A\ln(K/\chi)
 >\sigma T .
\]
This proves~\eqref{eq:failure-bonus} for every reachable
assignment by induction.

For the numerical bounds, let $q=(1-\delta)^4$ and use the
rational lower bounds $\ln(1+\eta)\geq a_+$ and
$\ln(1-\eta)\geq -a_-$, where
\[
 a_+=\eta-\eta^2/2+\eta^3/3-\eta^4/4,\qquad
 a_-=\eta+\eta^2/2+\frac{\eta^3}{3(1-\eta)}.
\]
The alternating series and the geometric tail bound give these
inequalities. Substitution of the listed fractions gives
\begin{align*}
 (1-q)a_+-qa_- &>\epsilon,\\
 \sigma r/C-a_- &>\epsilon,\\
 r\bigl(\epsilon/2-A\chi/(1-\chi)-\sigma\bigr)
      &> A(15\cdot347/500+\eta).
\end{align*}
The last right-hand side exceeds $A\ln(K/\chi)$ by
$\ln K\leq\eta$ and $\ln2<347/500$. The latter inequality follows
by truncating the exponential series at degree six.
For the three displayed comparisons, the differences of the
left- and right-hand sides exceed $10^{-7}$, $10^{-4}$, and
$2\cdot 10^{-2}$, respectively. All three checks compare
rational numbers.
\end{proof}

\subsection{Success with exact market queries}
\label{sec:exact-wealth}

\begin{corollary}[Success with the full market]
\label{cor:exact-market-success}
Suppose each proposal is half-integral and its full market
objective is within $\xi=1/(400P)$ of the infimum. The returned
root price meets every demand of each consistent hypothesis.
\end{corollary}

\begin{proof}
Appendix~\ref{sec:price-computation} gives the price computation.
At a half-integral price and history,
all utilities are half-integral. Along a step of size $1/4$ in
direction $v$, the difference between two utilities changes by at
most $1/2$. An option initially below the maximum can at most tie
at the end without exceeding the initially maximizing options.
Among initially tied options, the one with least gain loses the
least utility along the step. Its utility therefore gives the new
maximum. Summing over the experts gives
\begin{equation}
 \Phi(y+v/4)=\Phi(y)-\frac14\frac{\sum_e w_e g_e}{\sum_e w_e}.
 \label{eq:finite-step}
\end{equation}
The normalized gain is at most $4\xi=1/(100P)$ for every feedback.
View all active weights and suspended shares as one total.
Splitting and merging merely transfer weight. Applying parent
gains can increase the total by a factor at most $1+1/(100P)$
per probe, since the retained share has the same normalized
weights as the proposal. Thus the total remains below $2E_*$.
At the root $u_e\leq2E_*$ and $\chi/K<1/2$, so
$\langle\pi,H\rangle\leq A\ln(1+E_*)<\sigma r_0$.
This contradicts Lemma~\ref{lem:failure-bonus} if the root fails.
The root threshold is zero, so its return meets all demands of
the fixed consistent hypothesis. The argument applies to every
consistent hypothesis, including the one in
Section~\ref{sec:sign-reduction}.
\end{proof}

\section{Maintaining the exact market}
\label{sec:market}

Even for four fixed slots there are $(2R+1)^4$ possible bid tuples.
The operation bound allows a polynomial in the bit length of $R$,
so enumerating the tuples is too expensive. We store together the
tuples whose five options (four bids and abstention) have had the same
comparison outcomes at every proposal where the group was active.
These experts start with equal weights and receive identical updates.
Their common weight can therefore be stored once. The tuples in one
such class form the integer points of a cell in four dimensions.
In a pivot group the four coordinates are differences from the pivot
bid, so several original tuples may occupy the same point.

Computing a proposal requires many trial prices. At a trial $y$ we
need the objective $\Phi(y)$ and a \emph{subgradient}, a vector $g$
with $\Phi(z)\geq\Phi(y)+\langle g,z-y\rangle$ for every $z$.
This gives a supporting slope even at a tie. A trial comparison may
split a cell temporarily to evaluate the objective. Only comparisons
at a chosen proposal split it permanently, since they determine
future weight updates.

There are $Q=O(N^5(D+1))$ groups. We will show that each collects
$O(P^4)$ records over the run and that one comparison plane touches
$O(P^3)$ cells. Summing over the other cells by their representatives
also costs $\widetilde O(P^3)$ per group. This gives
$\widetilde O(Q(P^3+L)+N)$ operations per query and the same
amortized cost for maintenance per probe, meaning the bound holds
after summing maintenance over all probes.

\subsection{Groups, cells, and integer moments}
\label{sec:cell-count}

A group fixes the ordered four bid slots and, when there is a
pivot, its slot and depth. In a zero-threshold group the four
coordinates $x_i$ are the bids. In a pivot group put
$x_i=b_i-b_{\mathrm{pivot}}$. Once the historical pivot price is
fixed, the utility of option $i$ has the form $x_i+c_i(y)$ with
$c_i(y)$ affine in the trial price (a linear function plus a constant).
The outside option has
$x_0=c_0(y)=0$. Thus the five utilities depend only on $x$ and all
experts with that same $x$ are updated identically. The number of
experts represented by $x$ in a pivot group is
\begin{equation}
 M(x)=\max\{0,\,2R+1-\max_{0\leq i\leq4}x_i+\min_{0\leq i\leq4}x_i\}.
 \label{eq:multiplicity}
\end{equation}
Indeed the common pivot bid and the four resulting bids must all
belong to $[-R,R]$. Intersecting these five integer intervals for
the pivot bid gives~\eqref{eq:multiplicity}. The zero-threshold
group has multiplicity one on $[-R,R]^4$.

The support is the set of points of positive multiplicity. For either
group it is a bounded set of integer points described by difference
constraints, inequalities of the form $x_i-x_j\leq c$, with $x_0=0$.
In particular, pivot support requires
$\max_i x_i-\min_i x_i\leq 2R$. Pairwise utility comparisons insert
planes $x_i-x_j=c$ in the ten directions $0\leq i<j\leq4$.
Partition the group's integer support according to strict signs
and equalities at all actual proposal comparisons encountered so
far. The partition of real space by these planes is their arrangement.
A face consists of the points with a particular sign (below, on, or
above) for every plane. Including equality gives faces of lower
dimension as well. A cell consists of the integer points of one face
that belong to the support. We will use the elementary bound
$O(t^a)$ on the number of faces of $t\geq1$ planes in fixed dimension
$a$. Inserting a plane splits only faces it intersects. The pieces on
the new plane form an arrangement in dimension $a-1$. Each piece
creates at most two additional faces, so summing the dimension-$a-1$
bound over the $t$ insertions gives the claim, starting from a point
in dimension zero.
Keep the tightest integer lower and upper bounds in each
direction. This uses a constant number of constraints per cell.
The same representation serves for temporary restrictions.
All integer cutoffs needed for a new comparison can be computed
once per group in $O(L)$ comparisons, by binary search over the
bounded projection range. For an integer difference $t$, the tests
$t<c$ and $t\leq c$ mean $t\leq\lceil c\rceil-1$ and
$t\leq\lfloor c\rfloor$, respectively. This keeps ties exact.

For a cell $C$, store the five entries of a column $b(C)$
consisting of its unweighted multiplicity and the four first
moments, with every point counted $M(x)$ times in pivot groups.
The first entry counts experts and entry $j+1$ sums their $j$th
coordinates. These entries suffice because, wherever option $j$ wins,
each expert contributes the affine utility $x_j+c_j(y)$ before
weighting. Its sum is the $j$th coordinate sum plus $c_j(y)$
times the count. The outside option contributes zero.
An integer representative and the extrema of each projection
can also be computed in constant arithmetic. Indeed difference
constraints define a graph on the five indices. For each
$x_i\leq x_j+c$, give the edge $j\to i$ length $c$. Adding the
inequalities along a path from $j$ to $i$ bounds $x_i-x_j$ by its
length. A cycle of negative length would bound zero by a negative number.
Otherwise let $d_i$ be the shortest distance
from a fixed $j$ to $i$. These distances are finite because the
support supplies upper and lower bounds on each coordinate.
The triangle inequalities $d_i\leq d_k+c$ make $x_i=d_i-d_0$
an integer representative, and $x_i-x_j=d_i$ attains the shortest
path bound. Exchanging $i$ and $j$ gives the minimum.

\paragraph{Computing the moments.}
Partition pivot support by the attaining maximum and minimum
in~\eqref{eq:multiplicity}, breaking ties by index. These
restrictions are again difference constraints. The summand on
each part is a polynomial of constant degree. To eliminate a
coordinate, list its lower and upper bounds. Each is zero or
another coordinate plus an integer constant, where a constant
bound uses $x_0$ as its other coordinate. Partition the remaining
coordinates by which of these bounds attain the largest lower
and smallest upper bound. Compare these bounds to impose
nonemptiness and distinguish ties by index. The resulting
constraints are still differences. Sum the polynomial over the
inclusive integer interval. For a polynomial summand $p(t)$ choose
a polynomial $S$ with $S(t+1)-S(t)=p(t)$. Then the sum from $a$ to
$b$ is $S(b+1)-S(a)$ by cancellation. Such an $S$ has degree at
most $\deg(p)+1$, since taking a difference lowers the degree of
a nonconstant polynomial by one and its leading coefficient can be
matched successively. For each monomial the factors in the other
coordinates pass through the sum. Substituting the affine endpoints
therefore raises total degree by at most one. After four
eliminations, the number of terms and their degrees are bounded
by absolute constants. The calculations use integer cutoffs
and exact rational arithmetic of polynomial bit length.

\subsection{The weight vector on a cell}

At current depth $l$, store one vector $a(C)$ of length $D+1$
per cell. Its $l$th component is the active per-expert weight,
and components with indices less than $l$ are the retained shares of
suspended ancestors. Components with indices greater than $l$ are zero until a child is
called. At root initialization the active component is one.
Every expert represented by a cell has the same vector, since
all permanent utility comparisons agree there.

On choosing a proposal, insert its comparison planes in the
groups that bid. Each new cell inherits the entire weight vector
of its parent cell. Apply a uniform linear map to set the
retained and child components to $(1-\chi)a_l$ and $\chi a_l$,
respectively, from the old active component. The child's maps act
on components $l+1$ and above. Further splits continue copying all
suspended components, so the retained share at depth $l$ is still
$(1-\chi)a_l$ on return, with $a_l$ taken before the split.
Use the child's price to obtain feedback and apply
the factor $1+\eta g_e$ to component $l$ on each gain region.
To find these regions, order the five options by increasing
feedback gain and then index, and choose the first maximizing
option in that order. Each option region is a conjunction of at
most four strict or weak comparisons. The parent comparison
planes have already been inserted, so the representative's gain
is valid on the whole cell. Finally, a uniform map adds the
child component to the active one and sets the child component
to zero. This implements~\eqref{eq:recombine}.

\subsection{A tree for region queries and linear maps}
\label{sec:region-tree}

First consider a static set of $s$ distinct integer representatives
in four dimensions. We construct a tree in $\widetilde O(s)$
operations. It visits $\widetilde O(s^{3/4})$ nodes to process a
region defined by a constant number of comparisons. Each comparison
specifies a halfspace, the points on one side of its boundary plane.
It supports both sums and region updates with that traversal. For
example, a comparison $x_1-x_2<c$ accepts all the points of a node
if their largest difference is below $c$. If their smallest difference
is at least $c$, the node can be skipped. Only nodes straddling the
boundary require a closer look. The construction below bounds how
many such nodes a single boundary can meet.

At a node containing $h<2^{16}$ points, use a leaf that scans them.
Otherwise put $q=\lfloor h^{1/16}\rfloor\geq2$ and $k=\lceil h/q\rceil$.
In each of the ten directions sort projections and put planes at
the projections of the points of ranks $k,2k,\ldots<h$.
Coalesce duplicate levels. The open slabs consist of points whose
projection lies strictly between successive levels, below the first,
or above the last. Each open slab has at most $k$ points. Equality with a
level is a separate part. The arrangement has $O(q^4)$ faces
in all dimensions. Form a child for each face containing
points by sorting the tuple of slab or equality identifiers of
each point. Equality levels in all four directions $(0,i)$ fix
all four coordinates, so such a child contains a single point.
Every other child lies in an open slab in some coordinate direction
and therefore contains at most $k<h$ points. Since
$k=O(h^{15/16})$, we have $k\leq h^{31/32}$ for sufficiently large $h$.
The depth is $O(1+\log_2\log_2(s+2))$, and sorting at all nodes
costs $\widetilde O(s)$ since each level has disjoint point sets.
Integer powering and comparisons suffice to calculate $q$ and $k$.

For each query, write the integerized halfspace tests with
half-integer boundaries, for example $x_i-x_j<c+1/2$ for the
integer cutoff $c$. No point lies on a query boundary, and any
parallel partition plane has a different offset. Minima and maxima
of the projections certify inclusion in all tests or exclusion
by one test in constant time at a node. A child needing further
descent has points on both sides of some query boundary. For
one boundary, each such child face intersects the plane of the
boundary in its relative interior, meaning the interior within the affine
space spanned by the face. Restricting the $O(q)$
partition planes to this three-dimensional plane gives
$O(q^3)$ such children. They all lie in the same open slab
of the corresponding direction, so the sum of their sizes is
at most $k$. With a constant number of boundaries, the mixed
children have sizes $h_i$ satisfying
\[
 \sum_{\mathrm{mixed}} h_i^{3/4}
 \leq O(q^3)^{1/4}O(h/q)^{3/4}=O(h^{3/4}).
\]
The inequality is H\"older's inequality, bounding the sum of the
$3/4$ powers by the $3/4$ power of the total size times the $1/4$
power of the number of children. Inspecting the $O(q^4)$ children costs
$O(h^{1/4})$. Iterating
the inequality multiplies the bound by at most a constant at
each level. Since the depth is logarithmic in $\log_2(s+2)$,
this adds only a polylogarithmic factor to $s^{3/4}$.

At each node store the matrix $\sum_C a(C)b(C)^{\mathsf T}$ over its
representatives. Row $l$ contains the total count and coordinate
sums, weighted by the depth-$l$ component. A linear update $T$ on
all the cells changes this matrix to $T\sum_C a(C)b(C)^{\mathsf T}$
by distributivity. To apply a linear map on a wholly
included node, left-multiply its aggregate and compose the map
into a pending map for its descendants. Push that map when
descending, and recompute an updated parent's aggregate by
addition. Uniform maps act directly at the root. All matrices
have dimensions polynomial in $D=O(\log_2(N+1))$. Store each
sibling list in a balanced binary tree so that a lookup or
deletion of one record pushes maps along only a polylogarithmic
path. A table updated at construction and rebuild time maps each live
record identifier to its leaf. A region query can still scan a sibling list in linear time.

\subsection{Online subdivisions and exact queries}
\label{sec:market-report}

To insert or query a plane $x_i-x_j=c$, report cells whose recorded
integer extrema satisfy
\[
 \min_C(x_i-x_j)\leq c\leq\max_C(x_i-x_j).
\]
A reported cell either has an integer point on the plane or
has integer points straddling it. The segment between two such
points lies within the corresponding historical relative face
and meets the new plane. Distinct reported cells induce distinct
sign faces of the historical arrangement restricted to that
plane. Thus there are $O(P^3)$ reports for one plane. The count
includes coincident planes and lower-dimensional faces. This is the arrangement bound from Section~\ref{sec:cell-count}
applied within the three-dimensional space of the new plane.

On permanent insertion, remove each affected record and insert
its nonempty refinements with the inherited vector. A cell
strictly on one side at every integer point needs no update.
The omitted inequality is redundant on its integer set, so that
set is still precisely the intersection of the support with a
single sign face of all historical planes. Each of the $P$ proposals
inserts at most ten planes per group. Each plane reports $O(P^3)$
cells, and each reported cell produces at most three records, one
for each sign. Including the initial record, this gives $O(P^4)$
insertions per group over the entire run.

Maintain a collection of the static trees of
Section~\ref{sec:region-tree}, one for each occupied capacity
$2^j$. On insertion, build a singleton and merge equal
capacities as in a binary counter. The new capacity is the sum
of the old ones, and the rebuilt tree contains their live
records with current weights, obtained by pushing pending maps.
Deletion between rebuilds zeros the leaf and marks it dead. The
capacity counts insertions, including deleted records. The total
capacity built at each level over the run is $O(P^4)$ per group,
which gives $\widetilde O(P^4)$ total construction and
$\widetilde O(P^3)$ work per regional traversal across the
$O(\log_2(P+2))$ trees.

In each static tree also keep a two-dimensional reporting index
for each projection, on the pair of its minimum and maximum
for every cell. Sort by minimum in a balanced binary tree and
at each node build a binary tree sorted by maximum. Tie keys
include record identifiers. Counts in the second trees track
live records and are decremented along the appropriate paths
on deletion. The test on the minimum decomposes into
logarithmically many disjoint subtrees, the complete subtrees
encountered on a binary search for the cutoff. In their second trees
use the test on the maximum to report the live leaves, pruning
zero counts. The build, deletion, and lookup overhead is
polylogarithmic per stored or reported record, and these indexes
are rebuilt with the static tree.

For an objective query at $y$, first classify representatives
by their maximizing option, using a fixed tie order. The
aggregate on each option region supplies the weighted count
and weighted first moments of the records classified there.
These give the sum of the corresponding affine utilities and
their slopes as functions of $y$. Report the cells touched by the
trial comparison planes and deduplicate them. For each such cell
$C$, use its record identifier to look up its current weight
$a_l(C)$, pushing pending maps along the access path in
polylogarithmic time. With this weight, subtract the representative
contribution and add the contributions of the temporary subcells
using their exact moments. Specifically, if the representative chose
option $j$, the term to subtract is the sum of $x_j+c_j(y)$
over the entire cell, with multiplicities and current weight.
Its slope is subtracted at the same time. The integer cutoffs are
already known. In an unreported cell every comparison has a
fixed sign and the representative's option is valid throughout.
In a corrected cell the chosen option maximizes on its own
part, including at ties. The resulting affine function touches
the market objective at $y$ and is a global lower bound, so its
slope is a subgradient. Only four signed slots per group can
contribute to the common length-$N$ accumulator. Normalize
using the active weight count over all groups, including the
ones with zero utility.

\paragraph{Running example.}
Consider the group with four slots $(a,+1),(b,+1),(c,+1),(b,-1)$
and pivot $(a,+1)$ at depth zero. For relative bids
$x=(0,1,0,0)$ the pivot bid can be any integer in $[-R,R-1]$,
so $M(x)=2R$. On entry to the first child, this group has one
cell and weight vector $(1-\chi,\chi,0,\ldots,0)$, since it
was inactive at the root. The comparison between its first
two bids cuts at $x_1-x_2=p_a-p_b$. At a trial with $p_a=p_b$,
the exact query corrects the representative's contribution
by computing moments on the parts below, at, and above zero,
with any further comparisons imposed in the same way. If the
trial becomes the proposal, each new cell inherits the entire
weight vector and gets its own moments. For this plane alone,
the counter has four insertion slots and three live records.
For a region requiring $x_1-x_2>0$, the tree skips nodes with
projection maximum at most zero and takes the whole aggregate
when the minimum is positive. After the recursive return it
multiplies the retained component in each option region by
its gain factor.

The same procedure counts the exact active weight of integer
points satisfying a conjunction of a constant number of
comparison halfspaces. Classify each representative by the
conjunction, then correct the touched cells by temporary
subdivision. Equalities are pairs of weak inequalities. Once the
cutoffs are known, a count costs $\widetilde O(P^3)$ per group.
Together these procedures prove the costs stated at the start
of Section~\ref{sec:market}.

\paragraph{Bit lengths.}
Use powers of a fixed integer divisible by the denominators of
$\chi$ and $\eta$ as common denominators for weights and
pending maps. Along any update path the composed maps contain
each chronological elementary update at most once. Their
denominators therefore have $O(P)$ bits. A product of $O(P)$
elementary maps of bounded norm has entries of magnitude
$2^{O(P)}$. The global weight bound in
Section~\ref{sec:exact-wealth} gives numerators of $O(P+L)$ bits
for the exact version, including the fixed-degree moments and
their sums. For the sampled version,
Section~\ref{sec:sample-wealth} gives the corresponding bound.
Geometric records consist of constant lists of bounded integer
projections. Trial cutoffs and price arithmetic are treated in
Appendix~\ref{sec:price-computation}.

\section{Operation bounds}
\label{sec:counts}

Write $P$ for the number of proposals, $Q$ for the number of expert
groups, $N$ for the search dimension and $L$ for the bit length of
the search range. Each proposal calls the game oracle once. Finding
the proposal takes $O(N^2L)$ market queries for the objective and a
subgradient, plus $O(N^6L^2)$ operations for the ellipsoid geometry
(Appendix~\ref{sec:price-computation}). With the query and maintenance
costs of Section~\ref{sec:market}, total market and geometry work is
\begin{equation}
 \widetilde O\!\left(
 P\left[N^2L\bigl(Q(P^3+L)+N\bigr)
       +Q(P^3+L)+N^6L^2\right]\right).
 \label{eq:exact-cost}
\end{equation}

Appendix~\ref{app:sampling} constructs a deterministic sample once per
proposal in $\widetilde O(Q(P^3+L))$ operations. Constantly many
representatives per group suffice to preserve the gain within the
error allowed at the root. Each optimizer query now costs $O(Q+N)$.
All weight updates still use the full market, giving
\begin{equation}
 \widetilde O\!\left(
 P\left[N^2L(Q+N)+Q(P^3+L)+N^6L^2\right]\right).
 \label{eq:sample-cost}
\end{equation}

Substitute $Q=\widetilde O(N^5)$ and $P=O(N^{p_*}L)$
from~\eqref{eq:probe-bound}. The leading terms give the following
bounds on total market and geometry work.
\begin{center}
\begin{tabular}{@{}lll@{}}
\hline
Market & Leading term & After substitution \\
\hline
Full market at each trial price & $P(N^2L)QP^3$ &
  $\widetilde O(N^{7+4p_*}L^5)$ \\
One sample per proposal & $PQP^3$ &
  $\widetilde O(N^{5+4p_*}L^4)$ \\
\hline
\end{tabular}
\end{center}

The fourth power of $P$ pays for $\widetilde O(P^3)$ work per group
at each proposal. Reusing the sample saves the factor $N^2L$ for
repeated queries to the full market.

There is one oracle call per proposal. Each scans the arena and
costs $O(m+n)$ operations, with $m\leq n^2$ by the definition of
the arena. Computing each coordinatewise median by sorting adds at most
$O(NPD\log_2(P+2))$ operations, since each internal node uses its
children's prices and each leaf uses a history of length $D$.
These costs fit within the bounds above. The initial input scan
costs $O(m+n)$, and reward compression costs $O(n^{40})$. The
priority encoding and the final recovery of strategies and values
are accounted for in Section~\ref{sec:reductions}.

In the game reductions $N=n$. For mean payoff, $L=O(n^4)$, so
the factor $N^2L$ accounts for the six-power difference between
the displayed bounds. Since $p_*<38.5$, the exponents
$27+4p_*$ and $21+4p_*$ are strictly below $181$ and $175$,
respectively. For parity we have
$L=O((d+1)\log_2(n+1))$. Retaining the powers of $d+1$, the
exponents on $n$ are $7+4p_*<161$ and $5+4p_*<159$.
The fixed strict gaps absorb every polylogarithmic factor,
since $d\leq n$ and $L$ is polynomially bounded in $n$ in both
cases. This yields the ordinary big-$O$ bounds in
Theorems~\ref{thm:exact-market} and~\ref{thm:sampled-market}.
All intermediate numbers have polynomial bit length by the
compression, oracle, market, and price-arithmetic bounds.

\paragraph{Search size.}
The proof gives a branching factor of $23401$ below the root.
Even the running example has depth seven, for a total of
$r_0(1+r+\cdots+r^6)$ proposals with these parameters.
While the $P^4$ term dominates, lowering the probe exponent $p_*$
by one lowers the market exponent by four.

\subsection{Comparison with the weight-dependent bound}
\label{sec:weight-comparison}

Write $W=\max\{1,\max_{e\in E}|w(e)|\}$. To obtain both optimal
strategies with the algorithm of Comin and Rizzi~\cite[Section~4]{cominRizzi2017},
run it once on the original game and once with the players exchanged
and the rewards negated. Under positional play, negation reverses
the payoff of each resulting cycle. Positional determinacy then
identifies the strategy from the second run as optimal for Min in
the original game. The two runs still cost $O(mn^2W)$.

Balancing $mn^2W$ against $m+n^{175}$ in
Theorem~\ref{thm:sampled-market} gives the scale $W=n^{173}/m$.
Moving a polynomial factor below or above this scale favors the
Comin--Rizzi or sampled bound, respectively.

For a sharper comparison, compute the compressed rewards and use
whichever of the original and compressed vectors has the smaller
maximum absolute entry. Both preserve optimal strategies, and
Section~\ref{sec:sign-reduction} gives
\[
 L=O\!\left(\min\{n^4,\ \log_2(n+1)+\log_2(W+1)\}\right).
\]
With $c_*=5+4p_*\approx158.969$, equation~\eqref{eq:sample-cost}
gives $\widetilde O(m+n^{40}+n^{c_*}L^4)$ arithmetic operations.
The $n^{40}$ term pays for compression even when we end up using
the original rewards. Around $W=n^{c_*-2}/m$, the reward bound is
polynomial in $n$ and $L=O(\log_2(n+1))$. This gives the sharper
crossover scale $n^{c_*-2}/m$ up to polylogarithmic factors.

\begin{center}
\begin{tabular}{@{}lll@{}}
\hline
Arena & Headline crossover & Precision-sensitive crossover \\
\hline
Sparse, $m=\Theta(n)$   & $n^{172}$ & $n^{c_*-3}\approx n^{155.969}$ \\
Dense, $m=\Theta(n^2)$  & $n^{171}$ & $n^{c_*-4}\approx n^{154.969}$ \\
\hline
\end{tabular}
\end{center}

More precisely, for any fixed $\varepsilon>0$, if
$W\leq n^{c_*-2-\varepsilon}/m$, the Comin--Rizzi expression is
smaller than the precision-sensitive expression by a polynomial factor.
If $W\geq n^{c_*-2+\varepsilon}/m$, the precision-sensitive expression
is smaller by a polynomial factor. For the latter comparison, the
ratio $(\log_2(n+1)+\log_2(W+1))^4/W$ decreases in $W$ for
sufficiently large $n$, and the compression cap can only reduce the
numerator. For the mean-payoff bound in Corollary~\ref{cor:external-search},
the corresponding headline comparison is with $n^{58.70}$. Its crossover
is $W=n^{56.70}/m$, or $n^{55.70}$ for sparse arenas and $n^{54.70}$
for dense arenas. These crossovers compare worst-case upper bounds.

\subsection{Applying the Hajiaghayi--Mittal searches}
\label{sec:external-search}

For mean payoff we supply a sign oracle to the Hajiaghayi--Mittal
search. For parity we can invoke their theorem for locating a fixed
point directly. In both cases we count the graph work as well as the
work of their search.

\begin{proof}[Proof of Corollary~\ref{cor:external-search}]
\emph{Mean-payoff oracle.}
Section~\ref{sec:sign-reduction} gives $N=n$,
integer demands in $[-R,R]$, and $\log_2(R+2)=O(n^4)$. Every maximizer
of nonnegative surplus receives the required label, including ties.
This is the oracle hypothesis of Hajiaghayi and Mittal
\cite[Sections~5 and~11]{hajiaghayiMittal2026}. A successful price meets both demands on every coordinate. Scaling
and clipping it therefore gives a vector within $e$ of the fixed point. Lemma~\ref{lem:discount-recovery}
then gives both strategies, and their cycles give the original values.

\emph{Why the LP schedule applies.}
A schedule specifies the parameters of the recursion at successive
depths. Use all 83 blocks of the LP schedule, including its
prescribed repetitions. Within a block each expert bids on a fixed
number $v$ of slots, its \emph{arity}. A zero-threshold expert guesses
each demand in $[-R,R]$. A pivot expert names a pivot slot and an
earlier level, then guesses each demand minus the pivot demand in
$[-2R,2R]$~\cite[Section~5.1]{hajiaghayiMittal2026}. Thus each position
has at most $4R+1$ integer guesses. There are $2n$ slots,
$O(\log(n+2))$ levels and bounded arity, so the logarithm $B_{\rm exp}$
of the full expert count is $O(\log(R+2)+\log(n+2))$.
The price box in their Lemma~6.4 has radius $O(nR\log(n+2))$.
Its bit length and $B_{\rm exp}$ fit the schedule's
$\widetilde O(n^4)$ precision allowance.

The schedule limits how many past updates must be retained for each
tuple of slots. Its proof gives two bounds on the same mass passed
down the recursion. One compares the probabilities of drawing the
slots before and after descent. This uses only the slot distribution
\cite[Section~11.3, (C)]{hajiaghayiMittal2026}. The other counts
individual tuples consistent with a fixed hidden demand. Here each
slot has one true demand, and subtracting the pivot demand fixes
each relative bid. For a fixed pivot level there are at most
$(2n)^{v+1}$ possibilities, one slot choice for each of the $v$ bids
and one for the pivot. This is precisely the count needed for
their bound~(D). Both bounds thus apply to the same Bellman
hypothesis throughout the search. Their Lemmas~11.1--11.2 give a
successful root return with $O(1+B_{\rm exp})$ root trials.

\emph{Counting visits.}
At a given level, write $\widetilde O(n^X)$ for the number of visits
generated by branching within a root trial, and let $P_f$ be the
terminal value of $X$. The LP analysis multiplies this count by
$\widetilde O(n^4)$ root trials per search and by
$\widetilde O(n^2)$ searches for LP recovery. For a game the first
search already returns prices from which we recover both strategies.
We therefore charge $\widetilde O(n^{X+4})$ visits to this level,
including every root trial and every repetition within the search.

Their Section~11.4 converts each of the two mass bounds into a bound
on how long past updates can affect the search. Write $H$ for the
smaller resulting exponent. Each retained history then contains
$\widetilde O(n^H)$ updates.
Each visit treats $\widetilde O(n^{v+1})$ descriptions of bid slots
and pivots. For each description the cost of processing a history
of length $h$ is $\widetilde O((1+h)^{v-1+10^{-4}})$, and
preparing its thresholds costs $\widetilde O(n^4)$.
Price optimization is performed once per visit
\cite[Section~11.4 and Appendix~B]{hajiaghayiMittal2026}.
Multiplying by the visit count gives the following exponents on $n$.
\[
\begin{array}{ll}
 \text{history updates} & X+v+5+(v-1+10^{-4})H,\\
 \text{threshold preparation} & X+v+9,\\
 \text{price optimization} & X+4+\min\{2v+4,\max(v+7,13)\}.
\end{array}
\]
Each is two below the corresponding row of their Section~11.4.
Their Section~11.5 certifies that all three LP exponents are strictly
below $60.70$, as is the separate LP exponent $P_f+16$. Subtracting
two from the first three bounds gives a strict upper bound of
$58.70$ for the game. With their conservatively rounded parameters
the largest history-update exponent is $58.699493\ldots$, attained
within the thirty-ninth block. The script \texttt{check\_mpg\_schedule.py}
in the repository's \texttt{verification/v2} directory reproduces this
peak~\cite{comin2026verification}.
Each Bellman evaluation scans the
arena in $O(m+n)=O(n^2)$ operations, so all signs together cost
$\widetilde O(n^{P_f+6})$. This exponent is below $50.70$ because
$P_f+16<60.70$. Compression costs $O(n^{40})$. The strict margins
absorb the polylogarithms.
Retaining the LP visit allowance would give $O(m+n^{60.71})$.
Our model counts their sequential arithmetic, comparisons, and
operations on stored indices. Their bound on the sizes of rational
numerators and denominators carries over. Each Bellman scan combines
these prices with compressed rewards of polynomial bit length.

\emph{Parity via the fixed-point theorem.}
Apply their Theorem~2.2 directly. Our map sends $[-1,1]^n$ to itself.
Write $b=\log_2(1/t)$ and $k=\log_2(1/e)$, integers by the choices of
$t$ and $e$. Its contraction factor is at most $1-2^{-b}$ and
an error of $2^{-k}$ in the location of the fixed point suffices
for recovery. Their unary inputs $n,b,k$ can be written in
$O(n+b+k)$ steps. Their precision length
$L'=2+b+k+\lceil\log_2(n+2)\rceil$ is $O((d+1)\log_2(n+1))$.
Their algorithm charges $O(L'(n+L')^{39.967})$ bit operations
outside the evaluation of the map and requests $O(L'(n+L')^{34.29})$
evaluations
\cite[Section~11.5]{hajiaghayiMittal2026}. To implement an evaluation,
decode the dyadic input and scan all edges exactly. At requested
precision $s$, bisection locates the output coordinate between
consecutive multiples of $2^{-s}$ in $[-1,1]$. Returning the lower
one, or the coordinate itself at a grid point, gives error at most
$2^{-s}$ as required by their oracle. The input and output grids have
$O(L')$ fractional bits (their Section~10.1), so this takes
$O(m+nL')=O((n+L')^2)$ arithmetic and index operations.
Including these evaluations gives exponent $34.29+2<39.967$ on
$n+L'$, so the first cost still dominates. Since $d\le n$, we
obtain $\widetilde O(n^{39.967}(d+1))$, hence $O(n^{40}(d+1))$.
The recovery lemma and the signed priority encoding give the stated
outputs. The external computation uses polynomially many bits, and
the exact edge scores have polynomial bit length.
\end{proof}

There is a shorter, weaker route for mean-payoff games. Using the
grouped fixed-point theorem~\cite[Theorem~12.1]{hajiaghayiMittal2026}
with $L'=O(n^4)$ gives $O(n^{29.67}(n^4)^{27.88})=O(n^{141.19})$.
The cost $O(m+nL')$ per evaluation fits their Section~12 allowance
$\widetilde O(n^{v+1+10^{-5}}(L')^2)$ per visit, since $v\ge2$.
The improvement to $58.70$ uses the sequential price search directly.

\appendix
\section{Quantitative reward compression}
\label{app:compression}

We prove Lemma~\ref{lem:reward-compression} by specializing the
rank-sensitive compression argument of Hajiaghayi and Mittal
\cite[Theorem~8.2]{hajiaghayiMittal2026} to an integer lattice with a
single test radius. Write $s=m$, $M=2n^2$, and call an integer vector
$a$ a test if $\|a\|_2\le M$. This includes the tests in the lemma
because $\|a\|_2\leq\|a\|_1$. We will construct a list of vectors
such that, for each test, the sign of its first nonzero scalar product
with the list agrees with the sign of $w^{\mathsf T}a$. A test with
only zero products must keep its tie. Once these facts are proved,
we can encode the list in one integer reward vector by giving each
earlier entry more weight than all later entries together.
Since every vertex has an outgoing edge, $n\le s\le n^2$.

\paragraph{The lattice of unresolved tests.}
A lattice with basis $b_1,\ldots,b_k$ consists of their integer
linear combinations. The basis vectors are linearly independent and their number $k$
is the rank. The determinant is the $k$-dimensional volume
of the parallelepiped they span. For a lattice $\Lambda$ with basis matrix $A$, the matrix
$A^{\mathsf T}A$ of pairwise inner products is its Gram matrix.
The volume formula is $\det\Lambda=\sqrt{\det(A^{\mathsf T}A)}$. We take
the determinant in dimension zero to be one. Start with
$\Lambda=\mathbb Z^s$. At each stage write $V=\operatorname{span}\Lambda$
and let $A$ have the current basis as columns. The algorithm records
a sequence of vectors, called digits. A test whose scalar products
with all digits so far vanish will still belong to $\Lambda$.
We keep all basis lengths at most $H=2^{2s}(s+1)(M+1)$.

The Lenstra--Lenstra--Lov\'asz (LLL) algorithm changes a lattice
basis by integer column operations that preserve its integer span.
It produces a basis with controlled lengths. We use parameter $3/4$
and the following classical guarantees~\cite{lenstraLenstraLovasz1982}.
For a rank-$k$ lattice its first
basis vector has length at most $2^{(k-1)/2}$ times both the shortest
nonzero length and the $k$th root of the determinant. If
$b_i^*$ is the component of $b_i$ perpendicular to the earlier
basis vectors (the Gram--Schmidt construction), then
$\|b_i^*\|^2\le2\|b_{i+1}^*\|^2$. The coefficients of the earlier
$b_j^*$ in $b_i$ have absolute value at most $1/2$. Consequently, after LLL reduction
we may keep only the prefix through the last index $j$ with
$\|b_j^*\|\le M$, taking the empty prefix if there is no such index.
Every lattice vector of length at most $M$ survives: its last nonzero
integer basis coefficient gives an orthogonal component of length at
least the corresponding $\|b_i^*\|$. The retained basis vectors have
length at most $H$, by the two LLL inequalities.

\paragraph{One digit.}
Stop if the orthogonal projection of $w$ onto $V$ is zero, including
$V=\{0\}$. Otherwise divide this projection by its sup norm to obtain
$u$. Set $\epsilon=1/(8M)$. Take $C_{\max}=2^c$, where
$c=(s+1)(s+\lceil\log_2(1/\epsilon)\rceil+2)$.
Round the coordinates of $u$ on a dyadic mesh of width at most
$\epsilon/(2sC_{\max})$ by bounded bisection and project the rounded
vector onto $V$. The result $u_0$ satisfies
$\|u-u_0\|_2\le\epsilon/(2C_{\max})$.

We look for a short integer multiple of $u$ that is close to a vector
with integer scalar products on $\Lambda$. In the first stage of the
running example, the largest reward is $4M_0$ and every entry of
$u=w/(4M_0)$ is $0$, $1/2$, or $1$. Thus $2u$ is already integral,
and $\langle 2u,a\rangle$ has the sign of $\langle w,a\rangle$ for
every test $a$.
In general the target vectors lie in $V$ and must have integer
products with the current lattice. They form the \emph{dual lattice} $\Lambda^*$. Its basis matrix is
$A(A^{\mathsf T}A)^{-1}$, since taking scalar products with the
columns of $A$ sends these columns of the dual basis to the unit
vectors. The Gram formula gives determinant $1/\det\Lambda$.
For $C=1,2,4,\ldots,C_{\max}$ apply LLL to
\[
  \{(q u_0-z,q/C): q\in\mathbb Z,\ z\in\Lambda^*\}.
\]
A short vector here has small approximation error in its first
coordinates, and its last coordinate controls the multiplier $q$.
Stop at the first scale where the returned vector has length
$\lambda\le\epsilon$. Such a scale exists: the determinant is
$1/(C\det\Lambda)$, and $\det\Lambda\ge1$ since the Gram determinant
of an integer basis is a positive integer. The LLL determinant bound
at rank at most $s+1$ suffices by the choice of $c$.

If $q=0$, then $z\ne0$ and $|z^{\mathsf T}a|\le M\epsilon<1$
for every test still in $\Lambda$. Integrality forces this product to
vanish. Otherwise choose the sign so $q>0$. We have $q\le C$ and
$\|qu-z\|_2\le2\epsilon$; in particular $z\ne0$ since
$\|u\|_2\ge1$. Record $(z,q)$. For every remaining test with
$z^{\mathsf T}a\ne0$, the integer $z^{\mathsf T}a$ has magnitude at
least one, and $|(qu-z)^{\mathsf T}a|\le2M\epsilon<1$. Thus
$z^{\mathsf T}a$ and $qu^{\mathsf T}a$ have the same sign. Since
$a\in V$, projecting $w$ onto $V$ preserves its product with $a$,
and the normalization of $u$ multiplies it by a positive scalar.
The recorded digit therefore gives the sign of $w^{\mathsf T}a$.
In either case restrict $\Lambda$ to the kernel
of $z^{\mathsf T}$ and take the short LLL prefix described above.
The kernel consists of the lattice vectors $a$ with $z^{\mathsf T}a=0$.
It contains every unresolved test. Since $z$ is nonzero and belongs
to $V$, its kernel has smaller rank. Thus there
are at most $s$ stages.

\paragraph{Bounding all denominators together.}
A separate worst-case bound on each recorded $q$ would lose a power
of the dimension in the final bit length. Instead we charge $q$ to
the dimensions removed at its stage and to a ratio of determinants
that cancels across stages. Write $\Lambda_+$ for the retained
lattice, $h$ for the rank drop,
and $\Delta=\det\Lambda_+/\det\Lambda$. A basis of $\Lambda_+$
extends to a basis of $\Lambda$: the kernel of one integer row has
this property by the Euclidean algorithm, and a basis prefix retains
it. Project the additional basis vectors orthogonally to the complement
of $\operatorname{span}\Lambda_+$ inside $V$. Their lattice has
determinant $1/\Delta$ because the old basis volume is the retained basis volume times
the volume of the perpendicular projections of the added columns.
Its dual is $\Gamma=\Lambda^*\cap(\operatorname{span}\Lambda_+)^\perp$,
of rank $h$ and determinant $\Delta$.

For a recorded digit, $z\in\Gamma$. In the approximation lattice,
the basis of $\Gamma$ at last coordinate zero together with $(u_0,1/C)$
spans a rank-$(h+1)$ sublattice of determinant at most
$\Delta\lambda/q$. Indeed the distance of $(u_0,1/C)$ to the span
of those first $h$ vectors is at most $\|(u_0-z/q,1/C)\|=\lambda/q$.
Applying the LLL determinant bound to this sublattice and the
shortest-vector approximation to the full lattice gives
\[
 \lambda\le 2^s(\Delta\lambda/q)^{1/(h+1)}.
\]
Also $C>1$, since $q/C\le\epsilon<1$. At scale $C/2$ the returned
vector was longer than $\epsilon$, so its shortest length exceeded
$\epsilon/2^{s/2}$. Doubling $C$ shortens any vector by at most a
factor two. Thus $\lambda>\epsilon/2^{1+s/2}$. Raising the preceding
display to the power $h+1$ gives $q\le\Delta\,2^{s(h+1)}\lambda^{-h}$.
Since $h\ge1$, this is at most $\Delta K^h$ for $K=2^{3s+2}/\epsilon$.
For a stage with $q=0$, the projections of the old basis generate
the projected lattice of determinant $1/\Delta$. Among them are $h$
independent vectors of length at most $H$, so $1/\Delta\le H^h$.
Over the recorded stages, the product of the $\Delta$'s is the final
determinant times $\prod_{q=0}\Delta^{-1}$, since $\det\mathbb Z^s=1$.
The final determinant is at most $H^s$, and the rank drops sum to at
most $s$. Thus the product of recorded $q$'s is at most $K^sH^{2s}$. Its logarithm is
$O(s^2+s\log(M+1))$.

\paragraph{One integer reward vector.}
Start with $f=0$, $U=1$, and process the recorded pairs backwards.
Replace $f$ by $(2MU+1)z+f$ and $U$ by $4(M+1)(s+1)qU$.
The estimate $\|z\|_2\le(s+1)q$ preserves $\|f\|_2\le U$.
For any test, at its first nonzero digit in forward order the
integer product has magnitude at least one, while the accumulated
tail has scalar product of absolute value at most $MU$. The final
product thus has the prescribed sign with margin at least one.
A test with no such digit lies in the terminal span $W$, on which
$w$ vanishes. All digits are orthogonal to $W$. The product estimate
gives $\log_2(2+U)=O(s^2+s\log(M+1))$.

To keep the output denominator short, round $f$ coordinatewise to
multiples of $1/G$ for $G=8M(s+1)$ and project onto $W^\perp$.
Since $f\perp W$, this changes its scalar product with any test by
less than $1/2$ and preserves zero on $W$. For a terminal basis $A$,
put $D=\det(A^{\mathsf T}A)$, or $D=1$ for an empty basis.
The projection is $I-A(A^{\mathsf T}A)^{-1}A^{\mathsf T}$, so $D$
clears its denominators. Multiplying the projected vector by $GD$
gives an integer vector with all required signs. Since $D\le H^{2s}$,
each entry has $O(s^2+s\log(M+1))=O(n^4)$ bits.

\paragraph{Construction cost.}
Here $\log M=O(\log(s+1))$. At the start of each stage $A$ is integral
with $O(s+\log M)$ bits per entry. By Hadamard's inequality a determinant is at most the product of
the column lengths in absolute value. Applied to the Gram matrix and
its square submatrices, this gives $O(s^2)$ bits for their determinants. The dual basis and
projector have this common Gram denominator. The dyadic rounding uses
$O(s^2)$ bits, so clearing denominators in each approximation basis
gives integer entries of $O(s^2)$ bits. The retrieved row
$z^{\mathsf T}A$ is integral and has entries of $O(s^2)$ bits by the
bounds on $q$ and $A$. Successive two-column extended Euclidean
transformations reduce this row to its gcd followed by zeros. Each
uses coefficients bounded by twice the largest original absolute entry
plus one; the product of at most $s$ transformations has entries of
$O(s^3)$ bits. The remaining columns of the transformed basis give the
integer kernel. The LLL prefix resets the basis size for the next stage.

For clarity, an LLL call in ambient dimension at most $s+1$ with
integer entries of at most $b$ bits costs
$O((s+1)^6(b+\log(s+2))^2)$ rational operations and comparisons.
Indeed the initial product of prefix Gram determinants has logarithm
$O(s^2(b+\log(s+2)))$. Size reductions preserve it, and each swap
reduces it by a factor at most $3/4$. There are at most $s+1$
size reductions per forward or swap step. Recomputing Gram--Schmidt
data costs $O((s+1)^3)$ per reduction; nearest-integer search costs
$O((s+1)^3(b+\log(s+2)))$ comparisons. For the latter bound, squared
Gram--Schmidt lengths lie between the reciprocal of the initial
product and the product itself. Size-reduced earlier vectors therefore
have norms at most the square root of $(s+1)$ times that product's
square root. Each of at most $s+1$ subtractions in a pass increases
the current norm by at most a factor polynomial in the product and
$s+1$. The initial vector of a pass is original or previously reduced.
For reduced rationals, Gram--Schmidt coefficients have denominators
dividing prefix Gram determinants, by the projection formula. This
and the norm bounds give polynomial intermediate bit lengths.

There are $O(s^3)$ LLL calls with $b=O(s^3)$, for $O(s^{15})$ operations.
The row reductions and bounded roundings fit this cost: a Euclidean reduction of two
$b$-bit integers uses $O(b)$ divisions, each obtainable by $O(b+1)$
comparisons. The projections are rational matrix operations of
dimension at most $s$, and rounding $u$ only inspects its bounded
normalized coordinates. Each projection of $w$ is formed afresh from
the short basis and the input rewards. In the reverse pass there are
at most $s$ digit denominators of polynomial bit length. Thus the
construction fits $O(n^{40})$ arithmetic operations, independently of
the magnitudes of the input rewards, and every intermediate rational
has polynomial bit length in the binary input.

\section{Computing half-integral price proposals}
\label{sec:price-computation}

We compute a half-integral price within additive error $\xi$ of
the minimum of the normalized market objective in $O(N^2L)$ objective
and subgradient queries and $O(N^6L^2)$ other operations. The exact
implementation uses $\xi=1/(400P)$ and the sampled implementation
uses $\xi=2^{-24}$. In both cases $\log_2(1/\xi)=O(L)$.

The market objective can have a corner where two bids tie. At a trial
price $x$ we use a subgradient, a vector $g$ satisfying
$\Phi(y)\geq\Phi(x)+\langle g,y-x\rangle$ for every $y$.
Thus every price with a smaller objective lies on the side
$\langle g,y-x\rangle\leq0$. The ellipsoid procedure uses these
inequalities to find a good real price. The final rounding step uses
the form of the bids to preserve the objective bound at a half-integral
price, as the recursion requires.

\subsection{A box containing a minimizer}

Choose one option per expert and take the weighted average of their
affine utilities. Maximizing over all such choices gives $\Phi$,
since each expert can choose its own maximizing option. Thus $\Phi$
is a maximum of finitely many affine functions. In particular it is
continuous and convex, and each set $\{y:\Phi(y)\leq c\}$ is an
intersection of finitely many closed halfspaces.

If a coordinate grows in either direction, a positive-weight
zero-threshold group that repeats the opposite sign has utility
tending to infinity. Every other expert can abstain. Hence
$\Phi(y)\to\infty$ as $\|y\|_\infty\to\infty$.
The minimum is attained and the set of minimizers is bounded.
Choose an extreme minimizer $y^*$, one that lies in the interior of
no segment of minimizers. For example, among all minimizers, minimize
the first coordinate, then the second, and so on. If the point selected
lay inside such a segment, both endpoints would agree with it in every
coordinate by these successive choices.

At $y^*$, the equations of tied maximizing options
have full rank in the price coordinates. A nonzero direction
preserving all these ties would leave every maximum affine on a
short line segment through $y^*$. Their weighted sum would be
affine there and minimal at its midpoint, hence constant along the
segment. This contradicts extremality.
A tie between two bids has the form $y_i=\pm y_j+c$ with integer
$c$ of absolute value at most $2R$. A tie with the outside
option fixes a price to an integer, or to a signed history
price plus an integer of absolute value at most $2R$. This
description holds for sample representatives, since they are
integer points in the original group support.

Make a graph with one vertex per price coordinate and an edge for
each equation involving two coordinates. In each connected component
choose a root with price $z$ and follow a spanning tree. Substituting
along its edges expresses each price as
$\pm z+c'$, with
$|c'|\leq2NR$. Full rank supplies an additional equation in
each component. It either fixes a price by a tie with zero
utility or fixes $2z$ to an integer of absolute value
$O(NR)$. In the first case \(z\) is half-integral because the
history is half-integral. In both cases all prices in the
component are half-integral. These explicit bounds place an
optimal vertex at distance at least one from the boundary
of the sup norm box of radius
\[
 B_0=\max\{1,\max_{\mathrm{history}}\|y\|_\infty\}
                       +10(N+1)(R+1),
\]
using $1$ as the first term for empty history. The procedure
below chooses proposals of sup norm at most $B_0+1/2$, so along
the tree $B_0=O((D+1)(N+1)(R+1))$.

\subsection{An approximately minimizing price}

The normalized objective is $1$-Lipschitz in the sup norm, meaning
$|\Phi(x)-\Phi(y)|\leq\|x-y\|_\infty$. The same inequality holds
with the Euclidean norm on the right. A central cut keeps the half
of the current ellipsoid on one side of a plane through its center.
Start from the Euclidean
ball of radius $NB_0$ centered at the origin. At a center
inside the box use the subgradient central cut. A zero
subgradient certifies optimality. At a center outside the box
use a coordinate central cut that keeps the box. Retain the
best center in the box found so far. The ball of radius $\xi/2$
about $y^*$ lies in the box, and the Lipschitz bound puts every
point of that ball within $\xi/2$ of the optimal objective value.
If every center tested in the box is more than $\xi$ above the
minimum, every cut must retain that ball.

For $N\geq2$, use the central-cut ellipsoid update
\cite[(3.1.11)--(3.1.12)]{groetschelLovaszSchrijver1988}. For center
$c$, positive definite shape $M$, and nonzero cut normal $g$,
the current ellipsoid consists of the $x$ with
$(x-c)^{\mathsf T}M^{-1}(x-c)\leq1$. The ideal update is
\begin{align*}
 c'&=c-\frac{Mg}{(N+1)\sqrt{g^{\mathsf T}Mg}},\\
 M'&=\frac{N^2}{N^2-1}
       \left(M-\frac{2Mgg^{\mathsf T}M}{(N+1)g^{\mathsf T}Mg}\right).
\end{align*}
In unit-ball coordinates with the cut at first coordinate
zero, the new parallel radius is $N/(N+1)$ and the transverse
radius is $N/\sqrt{N^2-1}$. A point with first coordinate
$u\in[-1,0]$ in the unit ball has squared norm in the new
ellipsoid at most $1+2(N+1)(u^2+u)/N^2\leq1$.
Volume scales by the product of the radii, one parallel and $N-1$
transverse. By $\ln(1+x)\leq x$ for $x>-1$, the logarithm of this
product is at most $-1/(N+1)+(N-1)/(2(N^2-1))=-1/(2(N+1))$.
The rounded implementation below has volume factor at most
$\exp(-1/(4(N+1)))$. Choose an integer $T$ strictly larger
than $4N(N+1)\ln(2NB_0/\xi)$ by finding an upper bound on the
logarithm by doubling. If the ball of radius $\xi/2$ were
retained for $T$ cuts, its volume would exceed the final
ellipsoid volume. Thus $O(N^2L)$ cuts suffice. For $N=1$ the
same argument uses intervals and their exact midpoints.

\paragraph{Finite precision.}
Normalize $g$ exactly by its sup norm. Put
$\epsilon_M=1/(100N^2)$ and $\lambda=2^{-2(T+1)}$.
The ideal shapes satisfy
\[
 (N/(N+1))^2 M\ \preceq\ M'\ \preceq\ (N^2/(N^2-1))M ,
\]
where $A\preceq B$ means $u^{\mathsf T}Au\leq u^{\mathsf T}Bu$
in every direction $u$. In particular, a lower bound $\lambda I$
on a shape matrix gives a lower bound $\sqrt{\lambda}$ on each
semiaxis. Round
the center to within Euclidean error $\epsilon_M\sqrt\lambda$.
Round the entries of $M'$ symmetrically to error at most
$\epsilon_M\lambda/N$, then enlarge the result by $1+4\epsilon_M$.
At step $k\leq T$, the lower shape inequality and $N\geq2$
give $M'\succeq (NB_0)^2(4/9)^k I\succeq\lambda I$, provided
each preceding rounded shape dominates its ideal update.
Before enlargement the rounded
shape is between $(1-\epsilon_M)M'$ and $(1+\epsilon_M)M'$
by the row-sum bound on the rounding error. The enlargement
contains the ideal ellipsoid about the displaced center, since
the center error is at most $\epsilon_M$ in the $M'$ metric
and $(1+4\epsilon_M)(1-\epsilon_M)\geq(1+\epsilon_M)^2$.
The new shape is at most $(1+6\epsilon_M)M'$ and inflates
volume by at most $\exp(3N\epsilon_M)$. This gives the stated
rounded volume decrease. The new shape dominates $M'$, closing
the induction. It is also at most $2M$, giving the upper bound
$U_M=2^T(NB_0)^2$ on the eigenvalues.

With $s=\sqrt\lambda$ we have $\sqrt{g^{\mathsf T}Mg}\geq s$
and $\|Mg\|_2\leq U_M\sqrt N$. Approximate the square root
by comparisons of squares on a dyadic grid of spacing at most
$\min(s/2,\epsilon_M s^3/(8NU_M))$. An error $\Delta_s$ in
the square root changes its reciprocal by at most
$2|\Delta_s|/s^2$. The resulting displacement in the center
is at most $\epsilon_M s/2$. Round each center entry to
error at most $\epsilon_M s/(4N)$ to meet the required
Euclidean error. The ideal center displacement is at most
$\sqrt{U_M}$ because $\|Mg\|_2^2\leq U_M g^{\mathsf T}Mg$.
Over $T$ steps the center coordinates thus have $O(T+L)$ integer
bits, and the grids above use $O(T+L)$ fractional bits.
Each scalar rounding takes $O(T+L)$ operations
by bounded binary search, so the geometry uses
$O(TN^2(T+L))=O(N^6L^2)$ operations. Cut normals are exact
rationals of polynomial bit length from the market. The
exact formulas at one iteration have polynomial bit length
and the rounded geometry resets its precision at each iteration.

\subsection{Half-integral rounding}

At a tie, the objective depends on a relation between two prices.
For example, the tie $p_a+p_b=1$ in the calculation below could be
lost if the coordinates were rounded independently. We use one common
shift $u$ for every coordinate. Let $x$ be the best center found by
the ellipsoid procedure.
For $0\leq u<1$ define
\[
 y_i(u)=\tfrac12\bigl(\lfloor x_i+u\rfloor-\lfloor -x_i+u\rfloor\bigr).
\]
The formula changes sign when $x_i$ does. For $x_i$ an integer
or half-integer it returns $x_i$ for every $u$. For fixed $u$ it
is nondecreasing in $x_i$, so it keeps every coordinate between the
two adjacent half-integers. For uniform $u$, the mean of
$\lfloor a+u\rfloor$ is $a$: it rounds up on a fraction
$a-\lfloor a\rfloor$ of the interval. Applying this identity to
$a=x_i$ and $a=-x_i$ gives $\mathbb E[y_i(u)]=x_i$.
For signed coordinates $a,b$, the two floor differences
$\lfloor a+u\rfloor-\lfloor b+u\rfloor$ and
$\lfloor-b+u\rfloor-\lfloor-a+u\rfloor$ both lie in
$[\lfloor a-b\rfloor,\lceil a-b\rceil]$. Thus the difference
of rounded signed prices lies in the same interval. If $a-b\leq c$
for an integer $c$, then $\lceil a-b\rceil\leq c$, so the rounded
prices still satisfy the comparison. Reversing $a,b$ proves the
other direction, including equality. Comparisons with abstention
likewise persist, since they bound one signed coordinate by a multiple
of $1/2$. Consequently each option maximizing at $x$ still maximizes
at every $y(u)$, even if an additional option ties. Its utility is
affine, so averaging over $u$ gives $\mathbb E[\Phi(y(u))]=\Phi(x)$.
Try one $u$ in every open interval between the $O(N)$
breakpoints of the floors and choose the best resulting price.
The resulting price $y$ is half-integral and satisfies
$\|y-x\|_\infty\leq1/2$ and $\Phi(y)\leq\Phi(x)$. The needed floor
values can be found by $O(L)$ comparisons per coordinate.
The rounding itself is within the geometry budget, and its
$O(N)$ further objective queries fit the query budget.

In the running example, use the same four slots as in the
market-index example, now with threshold zero and bids
$(1,-2,-2,0)$. At the trial $p=(1/4,3/4,0)$ the bids at
$(a,+1)$ and $(b,-1)$ tie for maximum utility. Their
respective slopes $(-1,0,0)$ and $(0,1,0)$ are both valid
contributions to the market subgradient used in a central cut.
For $u=1/8$ the rounding gives $(1/2,1/2,0)$, and for $u=1/2$
it gives $(0,1,0)$. Both rounded vectors preserve $p_a+p_b=1$,
so the two bids remain tied.

\section{Sampled price markets}
\label{app:sampling}

At each probe one weighted sample serves all trial prices. Breaking a
tie between two bids can change an expert's gain from $-1$ to $+1$.
We therefore bound the mass of experts whose maximizing options differ
from their representative's. For any price $y$ and feedback $v$ this
bounds the difference between the normalized gains $G_{\rm true}(y,v)$
and $G_{\rm sample}(y,v)$ by $20/H$, where $H=2^{26}$.
For the sample objective $\Phi_{\rm sample}$, the optimizer chooses a
half-integral $y$ with $\Phi_{\rm sample}(y)\leq\min_z\Phi_{\rm sample}(z)
+\xi$, where $\xi=2^{-24}$. Applying~\eqref{eq:finite-step} to the
sample at that $y$ gives
\[
 G_{\mathrm{true}}(y,v)
 \leq G_{\mathrm{sample}}(y,v)+20/H
 \leq 4\xi+20/H<\rho
 \qquad(\rho=2^{-20})
\]
for every $v$, including the feedback returned later by the child.
The weight update uses the exact gains in the full market.

\subsection{Constant gain error and root success}
\label{sec:sample-wealth}

Suppose that every proposal satisfies this gain bound. Set $M=11/10$ and
\[
 b=(1-\chi)\eta\rho+\chi(M-1).
\]
A nonroot call with incoming total weight $S_0$ returns total
weight at most $MS_0$. Induct from the leaves, which return the
input weight. At total weight $S$ before a probe, the retained
weight after applying gains is at most
$(1-\chi)(1+\eta\rho)S$. The child returns at most $M\chi S$.
The total after this probe is therefore at most $(1+b)S$.
Since $rb<1/11$, the total factor at a nonroot node is at most
$(1+b)^r\leq 1/(1-rb)<M$. The same bound applies at every
completed prefix of its probes.

At the root, each weight return ratio is at most
$E_*(1+b)^{r_0}$. Its bonus is at most $\ln(1+E_*)+br_0$.
The explicit constants give $Ab<\sigma/2$, and the root
branching gives $A\ln(1+E_*)<\sigma r_0/2$. Consequently the
root's weighted sum of bonuses is below $\sigma r_0$, contradicting
failure by Lemma~\ref{lem:failure-bonus}. That lemma permits
any half-integral proposals with the stated exact weight updates.
This proves success
against all consistent hypotheses.

At a completed root probe the logarithm of the total weight is
$O(\log_2 E_*+br_0)=O(L)$. Along an active descent there are at
most $D$ nested weights, and a completed nonroot prefix
increases its incoming total by at most $M$. The logarithm of
the total, including the suspended shares, is therefore
$O(L+D+\log_2(D+1))$. The denominator argument is unchanged
from Section~\ref{sec:market}. This gives polynomial bit lengths
for all weights and their count and moment aggregates.

\subsection{A sample that preserves feedback gain}

At the start of one price optimization, fix an active group of
mass $S_g$. Counts include multiplicity and current per-expert
weight. In each of the ten directions $x_i-x_j$, the cumulative weight at
$h$ is the total weight of points with $x_i-x_j\leq h$. For
$1\leq k<H$, let the $k$th quantile be the first integer $h$ at which
this weight reaches $kS_g/H$. Several quantiles can coincide if
many bids have the same difference. Use each distinct level once
and keep its equality face separate from the open slabs on either
side. Every open slab has mass at most $S_g/H$, since otherwise
some positive multiple $kS_g/H$ would first be attained inside
that slab. The claim includes the end slabs.

The resulting planes define a finite partition into sign faces.
For each positive-mass face, choose a feasible integer
representative by difference constraints and give it the
entire true weight of that face. The number of faces depends
only on $H$. With at most $10(H-1)$ planes in four dimensions,
the arrangement bound of Section~\ref{sec:cell-count} gives
$O(H^4)$ faces per group. Enumerating slab and equality tuples
tests at most $(2H+1)^{10}$ tuples per group. These bounds give
large constants when $H=2^{26}$, and the operation counts here
are asymptotic. The
representatives are evaluated with the same five utilities as
true bids. Inactive groups retain their full mass in the
normalization and contribute zero utility and gain.

Fix a trial price and feedback vector. For a comparison whose
threshold is a quantile level, its strict signs and equality
are fixed on each face. Otherwise, signs can vary only on
faces in the single slab containing the threshold. This
includes any ties at that threshold. Hence all maximizing
option sets agree with those of the representatives outside
at most $10S_g/H$ of the group weight. The gain belongs to
$[-1,1]$, so the total discrepancy is at most $20S_g/H$.
Summing and normalizing gives a gain error of at most $20/H$,
uniformly over prices and feedback vectors.

The representatives have integer bids, and every zero-threshold group
repeating one signed slot retains positive mass. Thus the price box
and rounding argument of Appendix~\ref{sec:price-computation} apply
to the sample, giving the half-integral proposal used above.

\subsection{Exact construction within the operation bound}
\label{sec:sample-construction}

Given the quantile locations, each face mass is obtained from
a constant number of integerized comparisons by the exact
count procedure in Section~\ref{sec:market-report}. Thus all
face masses cost $\widetilde O(P^3)$ operations per group once
the levels are known. We obtain the levels with
polylogarithmically many expensive counts, using the following
description of each permanent cell's cumulative function.

\begin{lemma}[Cumulative multiplicities of a cell]
Fix a permanent cell $C$ and a direction $x_i-x_j$. The number
of experts in $C$ with $x_i-x_j\leq h$, counted with their
unweighted multiplicity, is a piecewise polynomial in the
integer cutoff $h$. Its degree is at most five, and the number
of integer intervals and the operations needed to compute
their endpoints are bounded by absolute constants.
\end{lemma}

\begin{proof}
Change the reference coordinate from $0$ to $j$ by
$y_v=x_v-x_j$ for $0\leq v\leq4$. Now $y_j=0$, and the inverse
is $x_v=y_v-y_0$. All historical differences and the spread in
the multiplicity formula are preserved. The additional test is
$y_i-h\leq0$. Each free coordinate has constant integer lower
and upper bounds on the bounded support. Partition first by
the attaining maximum and minimum for the multiplicity, as
in Section~\ref{sec:cell-count}. In each piece the summand has
degree at most one.

Apply the elimination procedure from
Section~\ref{sec:cell-count} while keeping $h$ as a parameter.
Bounds on an eliminated coordinate can now involve $h$ plus an
integer constant. Comparing bounds preserves the difference
form, with $h$ as one of the variables. Each elimination and
integer summation raises the degree by at most one. After four
eliminations, the answer is a sum of constantly many
polynomials of degree at most five restricted to integer
intervals in $h$. Mark every finite left endpoint and every
finite right endpoint plus one. Between marks the list of
active terms is fixed. All these boundaries are obtained by
constantly many integer operations on the original cutoffs.
\end{proof}

In each static bucket of the index, keep the sorted marks from
its cell records in each direction. Marks of dead records
may be retained until the bucket is rebuilt. The total cost
of computing and sorting the marks is $\widetilde O(P^4)$ per
group over the run. At a fixed market the per-expert weight is
constant on each cell. The group's weighted cumulative count
$F(h)$ is therefore polynomial of degree at most five between
consecutive marks in the union of the buckets. Deleted marks
only refine these intervals.

For one mass target, binary-search the marks of every bucket,
using the cumulative count of the \emph{whole group} at each mark.
Thus each bucket searches for the same crossing, even when the weights
are distributed unevenly among buckets. Include a sentinel below the
minimum support value and one at the maximum. Take the largest of
the below-target marks found in the buckets
and the smallest of their at-or-above-target marks, and call these
$u$ and $v$. No bucket can have a mark strictly between them,
so a single polynomial applies on the integers in $[u,v-1]$.
A polynomial of degree at most five is determined by its values
at six distinct integers. Evaluate the cumulative count at six
such integers and recover the coefficients by solving the six
linear equations over the rationals. If the interval contains
fewer than six integers, read all its values. Search this interval
using scalar polynomial evaluation and monotonicity of the
true cumulative count. The first integer meeting the target
is the quantile, or it is $v$ when every earlier integer falls
short. The scalar search takes $O(L)$ evaluations by building
the largest admissible offset from $u$ greedily in descending
binary powers. The number of expensive counts is
polylogarithmic in $P+2$, since there are $O(\log_2(P+2))$
buckets. Interpolation has fixed dimension and uses bounded
integer arguments and exact rational counts, so it preserves
polynomial bit lengths.

\paragraph{Running example.}
Take the pivot group from the market-index example at the first
child, when all its experts have weight $\chi$. In direction
$x_1-x_2=b_1-b_2$, let $K=2R+1$. There are $K-|j|$ pairs
$(b_1,b_2)$ with difference $j$ for $|j|<K$, and the other
three bids have $K^3$ choices. On integer cutoffs $0\leq h<K$
the cumulative weight is
\[
 F(h)=\chi K^3\left(K^2-\frac{(K-1-h)(K-h)}{2}\right).
\]
The count crosses half the total mass at $0$, so the sample keeps
the equality face $x_1=x_2$. Thus the trial comparison $p_a=p_b$
is exact on every sample face in this direction.

With a constant number of targets per group, a sample costs
$\widetilde O(Q(P^3+L))$ operations including mark maintenance
amortized over probes. Its $O(Q)$ terms give $O(Q+N)$ per objective
and subgradient query, as used in~\eqref{eq:sample-cost}.

\begin{samepage}
\section*{Acknowledgments}
The author used OpenAI's GPT-6.2 models to explore algorithmic
refinements, develop and check proof arguments, prepare verification scripts,
and draft and edit the manuscript. The author used Anthropic's Claude
Opus-5.5 and Google's Gemini 4 Neon for independent checks of the
results and proofs in both versions. The author personally verified
the results and proofs and takes full responsibility
for the content of this manuscript.\par
\end{samepage}

\bibliographystyle{plain}
\bibliography{references}

\begin{thebibliography}{10}

\bibitem{bjorklundSandbergVorobyov2004}
Henrik Bj{\"o}rklund, Sven Sandberg, and Sergei Vorobyov.
\newblock Memoryless determinacy of parity and mean payoff games: {A} simple
  proof.
\newblock {\em Theoretical Computer Science}, 310(1--3):365--378, 2004.

\bibitem{comin2026verification}
Carlo Comin.
\newblock Verification scripts for mean-payoff and parity games.
\newblock
  \href{https://github.com/carlocomin/explicit-mpg-parity-bounds/tree/36cbfc545f7515e755e5caebad8ea3b1fe593cb5/verification/v2}{Revision
  \texttt{36cbfc5}}, 2026.
\newblock
  \newline\mbox{\url{https://github.com/carlocomin/explicit-mpg-parity-bounds}}.

\bibitem{cominRizzi2017}
Carlo Comin and Romeo Rizzi.
\newblock Improved pseudo-polynomial bound for the value problem and optimal
  strategy synthesis in mean payoff games.
\newblock {\em Algorithmica}, 77(4):995--1021, 2017.
\newblock
  \href{https://doi.org/10.1007/s00453-016-0123-1}{doi:10.1007/s00453-016-0123-1}.

\bibitem{ehrenfeuchtMycielski1979}
Andrzej Ehrenfeucht and Jan Mycielski.
\newblock Positional strategies for mean payoff games.
\newblock {\em International Journal of Game Theory}, 8(2):109--113, 1979.

\bibitem{fearnley2026contraction}
John Fearnley.
\newblock How {OpenAI} solved the {$L_\infty$}-norm contraction problem in
  polynomial time.
\newblock \href{https://arxiv.org/abs/2612.02217v1}{arXiv:2612.02217v1}, 2026.

\bibitem{frankTardos1987}
Andr{\'a}s Frank and {\'E}va Tardos.
\newblock An application of simultaneous {Diophantine} approximation in
  combinatorial optimization.
\newblock {\em Combinatorica}, 7(1):49--65, 1987.

\bibitem{groetschelLovaszSchrijver1988}
Martin Gr{\"o}tschel, L{\'a}szl{\'o} Lov{\'a}sz, and Alexander Schrijver.
\newblock {\em Geometric Algorithms and Combinatorial Optimization}, volume~2
  of {\em Algorithms and Combinatorics}.
\newblock Springer, Berlin, Heidelberg, 1988.

\bibitem{hajiaghayiMittal2026}
Mohammad Hajiaghayi and Danny Mittal.
\newblock Explicit polynomial bounds for linear programming and maximum-norm
  fixed points.
\newblock \href{https://hexagonmath.org/2612.00833v1}{Hexagon 2612.00833v1},
  2026.
\newblock December 8, 2026.

\bibitem{jurdzinski1998}
Marcin Jurdzi{\'n}ski.
\newblock Deciding the winner in parity games is in
  {$\mathrm{UP}\cap\mathrm{co\mbox{-}UP}$}.
\newblock {\em Information Processing Letters}, 68(3):119--124, 1998.

\bibitem{lenstraLenstraLovasz1982}
Arjen~K. Lenstra, Hendrik~W. Lenstra, Jr., and L{\'a}szl{\'o} Lov{\'a}sz.
\newblock Factoring polynomials with rational coefficients.
\newblock {\em Mathematische Annalen}, 261:515--534, 1982.

\bibitem{luXiaoFang2026stochastic}
Tianhang Lu, Han Xiao, and Qizhi Fang.
\newblock A polynomial algorithm for stochastic mean-payoff games with a fixed
  number of random positions.
\newblock \href{https://arxiv.org/abs/2611.35463v1}{arXiv:2611.35463v1}, 2026.

\bibitem{openai2026strongly}
{OpenAI}.
\newblock Strongly polynomial linear programming.
\newblock
  \href{https://github.com/openai/math/blob/main/preprints/Strongly-polynomial-linear-programming-November-24-2026/paper.pdf}{OpenAI
  Math Release preprint}, 2026.
\newblock November 24, 2026 edition.

\end{thebibliography}

\end{document}